\documentclass[12pt]{iopart}

\usepackage{iopams}
\usepackage{graphicx}
\usepackage{hyperref}

\usepackage{amsfonts}
\usepackage{amssymb}
\usepackage{mathrsfs}  

\usepackage[colorinlistoftodos]{todonotes}
\usepackage{epstopdf}

\usepackage{color}
\usepackage{subfigure}
\usepackage{afterpage}
\usepackage[normalem]{ulem}

\DeclareGraphicsExtensions{.pdf,.png,.jpg,.jpeg,.eps}
\def\be{\nopagebreak[3]\begin{equation}}
\def\ee{\end{equation}}
\def\ba{\nopagebreak[3]\begin{eqnarray}}
\def\ea{\end{eqnarray}}
\newcommand{\bfig}{\begin{figure}[h]}
\newcommand{\efig}{\end{figure}}

\def\lp{\ell_{\rm Pl}}
\def\t{\tilde}
\def\h{\hat}

\def\f{\frac}
\def\be{\nopagebreak[3]\begin{equation}}
\def\ee{\end{equation}}
\def\ba{\nopagebreak[3]\begin{eqnarray}}
\def\ea{\end{eqnarray}}
\def\ig{\includegraphics}

\def\rhopl{\rho_{{}_{\rm Pl}}}

\def\lpl{\ell_{{}_{\rm Pl}}}

\def\ig{\includegraphics}
\def\He{\mathcal{H}_{\{e_k\}}}

\def\T{\mathcal T }

\def\rmd{{\rm d}}

\def\dd{{{\rm d}}}

\def\vx{\vec{x}}
\def\vk{\vec{k}}

\def\lcdm{$\Lambda{\rm CDM}~$}

\def\planck{{PLANCK} }
\def\klqc{k_{{}_{\rm LQC}}}

\def\TT{\rm TT}
\def\TE{\rm TE}

\def\SA{the {\it SA\,\,}}

\def\H{\mathcal{H}}

\def\Q{\mathcal{Q}}
\def\U{{\mathcal{U}}}

\def\SU(2){\rm SU(2)}
\def\su(2){\rm su(2)}

\def\pp{p_{\phi}}
\def\v{\vec}

\begin{document}

\title{Loop Quantum Cosmology: A Review of the Current Status} 

\author{Abhay Ashtekar}
\address{Physics Department, Penn State, University Park, PA 16802,
    USA}
\ead{ashtekar.gravity@gmail.com}
\author{Beatriz Elizaga Navascu\'es }
\address{Department of Physics,  
University of Castilla - La Mancha, 45071 Toledo, Spain.}
\ead{beatriz.elizaga@uclm.es }
\author{Javier Olmedo}
\address{Departamento de F\'isica Te\'orica y del Cosmos, Universidad de Granada, Granada 18071, Spain}
\ead{javolmedo@ugr.es}

\begin{abstract}
Quantum Riemannian geometry underlying loop quantum gravity leads to significant modifications of Einstein's equations at the Planck scale {that naturally resolve} the big bang singularity, without  any additional inputs. This resolution has unforeseen consequences both at the conceptual and observational levels. Over the past two decades, a number of research groups have systematically analyzed them from various angles, ranging from mathematical and numerical investigations within this paradigm, to detailed comparisons with the observational data of the PLANCK satellite mission. This article provides a brief overview of the evolution and the current status of loop quantum cosmology at a level accessible to non-experts.

\end{abstract}

\section{Introduction}
\label{s1} 

Loop quantum gravity (LQG) is a leading approach to unifying general relativity (GR) with quantum physics.  At its heart is the central lesson of GR: Gravity is a manifestation of spacetime geometry. {To incorporate this feature Einstein had to introduce a new syntax, using Riemannian geometry, {to adequately describe the physical universe}. Quantum gravity requires an even more radical shift. The necessary syntax uses \emph{quantum} Riemannian geometry, 
and was systematically introduced by LQG researchers in the 1990s (for reviews, see, e.g. \cite{al-lqg,Rovelli2004LQG,thiemann-lqg,ab-lqg}). {Over the last two decades, quantum geometry has been extensively used to explore physics very near the big bang and deep inside black holes. In these extreme regimes,} one can no longer assume that space-time is well approximated by a smooth continuum, {whence predictions of general relativity can no longer be trusted}. Indeed, already in 1950 Einstein advised us not to attribute physical significance to the big bang singularity of GR \cite{Einstein1950}:
\begin{quote}

\sl{``One may not therefore assume the validity of field equations at very high density of field and matter and one may not conclude that the `beginning of the expansion' must mean a singularity in the mathematical sense. {All we have to realize is that [Einstein's] equations may not be continued over such regions}."}

\end{quote}
\noindent {Quantum geometry effects of LQG dominate in the Planck regime,} creating an `effective repulsive force' that overwhelms the classical gravitational attraction, thereby preventing the big bang singularity. It is but natural, then,  that a great deal of effort was devoted to checking the robustness of this mechanism and understanding its multifarious implications for conceptual, mathematical and observational fronts. The purpose of this article is to provide a brief overview of these advances addressing both beginning researchers and experts in cosmology and quantum gravity. Since these developments span two decades and thousands of papers, unfortunately we will have to leave out \emph{many} interesting results. Our goal is to present a coherent picture of the evolution of ideas and the current status of Loop Quantum Cosmology (LQC), using broad brush strokes.

In LQG, one begins by casting GR as a dynamical theory of spin-connections, thereby shifting the emphasis away from metrics to connection 1-forms, as in Yang-Mills theories that describe strong and electro-weak forces \cite{Ashtekar1986PRL,Ashtekar1987PRD,Ashtekar_2021}. 
One then uses non-perturbative methods from gauge theories in the passage to quantum theory. There is, however, a key difference: we no longer have a space-time metric in the background. This background independence has an unexpectedly strong implication: the {general relativity analog of the standard Heisenberg algebra} --called the \emph{holonomy-flux algebra}-- admits a \emph{unique} representation by operators on a Hilbert space that respects background independence  \cite{Lewandowski_2006,Fleischhack_2008}. This construction is mathematically precise: the measure on the infinite dimensional configuration space that determines the quantum inner product is defined rigorously and observables are represented by self-adjoint operators; there are no hidden infinities. Interestingly, geometric operators representing areas of surfaces, volumes of regions, etc. have discrete eigenvalues. They are `quantized' in the same sense as the observables $(\hat{H},\, \hat{L}^2,\, \hat{L}_z)$ of the Hydrogen atom are. Consequently, Riemannian geometry is inherently quantum mechanical.  This fundamental feature of LQG emerges as a direct consequence of three ingredients: (i) the recasting of GR as a dynamical theory of connections; (ii) the absence of background fields; and (iii) the use of non-perturbative methods.

As discussed in section \ref{s2}, this structure descends, step by step, to the symmetry reduced GR used in cosmology. While several important issues pertaining to quantum dynamics in full LQG remain open, dynamics in the LQC sector is well understood, and has been analyzed in detail using Hamiltonian methods \cite{Ashtekar_2006,aps1}, the sum over histories approach  \cite{Ashtekar_2010a,Ashtekar_2010b}, and in the consistent histories framework \cite{Craig_2013,craig2016}. These diverse investigations led to the same conclusion: In striking contrast with the first explorations of the early universe by Wheeler, DeWitt and others, the Big Bang singularity is resolved and replaced by a bounce {\cite{bojowaldprl01,aps1}}. The bounce is robust, all physical quantities remain finite there and, as one would expect, matter density and curvature reach their upper bounds at the bounce \cite{acs}. These results have overturned the long-held view --still prevalent in many circles-- that the universe began with a big bang singularity. Among leading cosmologists, the current mainstream consensus is that the commonly held view is incorrect \cite{BigBangYouTube}; now the big bang refers simply to a hot phase in the history of the early universe at which nothing at all diverges. It is fair to say that LQC provided the first detailed analysis that then led to this shift.

Over the last decade, several groups have investigated observational consequences of the bounce mostly, but \emph{not} exclusively, using the inflationary scenario (for reviews, see e.g. \cite{Ashtekar:2015dja,Agullo:2016tjh,Agullo-Handbook}). {Currently, our best observational window to the early universe is provided by the Cosmic Microwave Background (CMB). The CMB observations refer to scalar and tensor modes of cosmological perturbations on a Friedmann-Lema\^{i}tre-Robertson-Walker (FLRW) background.} In the standard inflationary scenario one assumes that the universe originated in a big-bang and the quantum state of perturbations is the Bunch-Davies (BD) vacuum at the `onset' of inflation
\footnote{More precisely, the onset of the \emph{relevant part} of inflation, when the pivot mode used by CMB missions exits the Hubble horizon. (The WMAP mission chose the co-moving pivot mode to be $k_\star =  2\times 10^{-3} {\rm Mpc}^{-1}$\!\!, while PLANCK chose $k_\star = 5\times 10^{-2} {\rm Mpc}^{-1}$.) Modes that exited the Hubble horizon well before this time cannot be directly observed in the CMB: their physical wavelength is too large today.}
which is, so to say, in the `middle of the evolution'. Since it is impossible to specify the initial condition at the big bang singularity, it remains unclear as to how and why the state finds itself in the BD vacuum at the `onset', in spite of non-trivial dynamics between the big bang and this event.

{By contrast, being regular, the big bounce provides a natural event to start the evolution both for the background FLRW quantum geometry and for the quantum fields representing scalar and tensor perturbations thereon.} Curvature at the bounce provides an LQC length scale $\mathfrak{L}_{\rm LQC}$. One finds that for modes whose physical wave-length at the bounce is smaller than $\mathfrak{L}_{\rm LQC}$, the evolved quantum state at the `onset' of inflation is indistinguishable from the BD vacuum. These modes correspond to $\ell> 30$ in the spherical harmonic decomposition. Thus, LQC predictions agree with those of standard inflation for these modes, for which the statistical errors are negligible. But for larger angular scales, with $\ell < 30$, {quantum gravity effects near the bounce leave an imprint, leading to} departures from the observable predictions of standard inflation. Even though statistical errors are larger for these modes, certain anomalies have been found persistently starting from the first WMAP observations to the final results from the PLANCK mission (see, e.g., \cite{Schwarz:2015cma}). Therefore the $\ell < 30$ regime has attracted attention. A number of groups have shown that LQC effects alleviate several anomalies (see, e.g., \cite{agjs,Agullo:2021oqk,ags,K:2023gsi,non-osc-sles2}). One of them also investigated the consequences of LQC pre-inflationary dynamics for the standard 6-parameter cosmological model
\cite{Planck2018Parameters}. The LQC values of 5 of them are indistinguishable from standard inflation. But for the sixth --the optical depth $\tau$, for which the observational error bars are $\sim\!\! 13\%$-- the LQC value is  $\sim\!\! 10\%$ higher. Planned missions should determine this parameter to $1\%$ accuracy \cite{Fialkov_2016}. Perhaps the most interesting aspect of the current status of LQC is that it provides a concrete illustration of the fact that a quantum gravity theory can be rooted in rather lofty concepts --such as quantum geometry-- and, at the same time, lead to testable observational predictions.

The review is organized as follows. {In section \ref{s2} we first discuss the results on the resolution of the big bang singularity in the spatially flat FLRW cosmologies, and then their extension to  other cosmological models with increasing generality. In all cases, the big bang is replaced by a big bounce --with a `quantum bridge' connecting the contracting and expanding branches-- and there is excellent agreement with general relativity away from the Planck regime. Section \ref{s3} discusses quantum fields propagating first on classical cosmological space-times, and then on \emph{quantum geometries} that must be used in the Planck regime near the bounce. In section \ref{s4} we turn to scalar and tensor modes of cosmological perturbations that are used to predict the CMB power spectra. We first discuss the underlying classical theory and then pass to the quantum description of these modes using the framework outlined in section \ref{s3}. Thanks to the availability of the quantum field theory on quantum geometries, one can discuss the evolution of these modes all the way from the big bounce to the end of inflation to obtain a primordial power spectrum that encodes the LQC effects. As indicated above, the LQC power spectrum is indistinguishable from that of standard inflation for the high frequency ($\ell \gtrsim 30$) modes but there are modifications at low frequencies. These modifications and their observable consequences, mentioned above, are discussed in section \ref{s5}. Section \ref{s6} provides a summary of the current status and open issues. Several topics that are not needed for the main discussion but are likely to be of interest to various subgroups of researchers are discussed in \ref{a1} and B.

\section{From the Big Bang to the LQC Big Bounce}
\label{s2} 
	
{In the very early universe quantum gravity effects are expected to dominate because the curvature and matter density reach and surpass the Planck scale in GR. The necessity of including these effects was recognized early-on by pioneers including Misner \cite{Misner1972}, DeWitt \cite{dewitt-qg} and Wheeler \cite{Wheeler1968}. However, the framework they proposed --widely known as the Wheeler-DeWitt (WDW) theory-- remained rather formal for some three decades. Once the Hilbert space on the space of physical states was spelled out, it became clear that the big bang singularity persists even in the simplest FLRW model \cite{aps1,halliwell-qc}. As discussed in section \ref{s1}, the situation is very different in LQC. In this section we will first explain why and how the big bang singularity is resolved in the simplest FLRW model;  
then summarize the extensions of these results to include spatial curvature, inflationary potentials, anisotropies and the simplest inhomogeneities; and conclude with a discussion of recent developments.}
	
\subsection{LQC from LQG}
\label{s2.1}	

The starting point of LQG was a specific Hamiltonian framework for general relativity in the globally hyperbolic setting. The phase space consists of a (real) connection one-form  $A^{i}_a$ and triads $e^a_i$ on a Cauchy surface $\Sigma$, where $a$ is a spatial index referring to $\Sigma$, and $i$ an internal index, labeling the triad vectors, that takes values in the Lie-algebra $so(3)$ of the rotation group $SO(3)$. Thus, $q_{ab} := e_a^i e_b^j\, k_{ij}$, with $k_{ij}$ the Cartan-Killing metric on $so(3)$, is a positive definite metric on $\Sigma$.
	
The connection one-form $A^{i}_a$ carries the physical information contained in the extrinsic curvature of $\Sigma$, providing the `time derivative' of the metric {$q_{ab}$}. It plays the role of a configuration field, with canonical momentum given by triads $E^a_i=\sqrt{q}\,e^{a}_{i}$ with density weight one. {The pair $(A^i_a,E^a_i)$ describes the gravitational sector of the phase space of general relativity. As in any gauge theory, by path ordered exponentiation, the connection 1-form $A_a^i$ associates to any curve $c$, with end points, a group element, called the holonomy.
Similarly, the integral of the vector density $E^a_i$ on a 2-surface $S$ provides the analog of the electric flux in the Maxwell theory. In the quantum theory, the holonomies and fluxes become operators. Their commutators lead to the fundamental uncertainty relations in LQG.
	
As in gauge theories, to obtain the quantum kinematic framework one has to find  a representation of the 
holonomy-flux algebra $\mathcal{A}$ on a Hilbert space. {Recall that in Minkowskian quantum field theories, the Fock representation is picked out by the fact that there is a unique Poincar\'e invariant state  --the vacuum--  that is \emph{cyclic}, i.e., the Fock space is generated by the repeated action of the field operators on it. In LQG, then, it is natural to seek a cyclic state that is diffeomorphism invariant, and build the full Hilbert space by the repeated action of elements of $\mathcal{A}$. One of the most powerful results of LQG is that $\mathcal{A}$ admits a \emph{unique} diffeomorphism invariant cyclic state \cite{Lewandowski_2006,Fleischhack_2008}!} The main idea underlying LQC is to apply the same quantization techniques to spacetime models where $(\Sigma, q_{ab})$ is a homogeneous space.}
	
For illustrative purposes, {in this section we will restrict ourselves to the simplest case: spatially flat FLRW space-times. The spatial metric is now determined entirely by the scale factor $a$.} Fluxes of $E^a_i$ across surfaces are described by a variable $p$ that is proportional to $a^2$. 
{The connection can be expressed using a fixed co-triad $\mathring{e}_a^i$  as $A_a^i= c\, \mathring{e}_a^i$. It suffices to restrict oneself to straight edges, and for these} the holonomies $h_\mu$ are given simply by $\exp(i\mu c/2)$, where $\mu\in \mathbb{R}$ is an edge label. 

The holonomy-flux algebra greatly simplifies in the cosmological case. Furthermore, the symmetry reduction of phase space restricts the set of all spatial diffeomorphisms to just dilations. Remarkably, just as in full LQG, the requirement of `background independence' under these residual diffeomorphisms suffices to select a \emph{unique} representation of the quantum algebra \cite{ac-uniqueness,eht-uniqueness}. {The Hilbert space $\H_{\rm LQC}^{\rm geo}$ of quantum states of geometry provided by this representation inherits many of the key features of the Riemannian quantum geometry of LQG. For instance, the elementary excitations of geometry are again 1-dimensional, polymer-like, obtained by the action of holonomy operators $\h{h}_\mu$, labeled by 1-dimensional edges $\mu$. Therefore LQC is often said to provide a `polymer representation' of the quantum algebra $\mathcal{A}$. It is simplest to characterize the Hilbert space $\H_{\rm LQC}^{\rm geo}$ } in the $p-$representation: It is the space of square integrable functions on the real line, \emph{but with respect to a certain discrete measure} {\cite{abl-lqc,v-kinematics}. It carries a self-adjoint momentum operator $\h{p}$ (or a scale-factor operator $\h{a}$), as well as a 1-parameter family of holonomy operators $\h{h}_\mu = \widehat{\exp (i\mu c/2)}$, labeled by $\mu$. However, $\h{h}_\mu$ fails to be weakly continuous with respect to $\mu$, so there is \emph{no} operator corresponding to the connection $c$ itself. None of these features, tied to the quantum nature of geometry of LQC, are realized in the Wheeler-DeWitt theory! Indeed, the LQC `polymer' quantization is} {\emph {inequivalent}} to the standard one employed in the Wheeler-DeWitt theory already at the kinematic level because the  quantum states square-integrable w.r.t. \emph{inequivalent} measures in the two theories. This is a key reason why the big bang singularity is resolved in LQC but not in the Wheeler-DeWitt theory. 
{\footnote{Interestingly, the first paper on singularity resolution in LQC \cite{bojowaldprl01} used standard Schr\"odinger quantization as in the Wheeler-DeWitt theory but assumed that the extrinsic curvature is periodic taking values in $S^1$ rather than $\mathbb{R}$. During a 2002 Schr\"odinger Institute workshop it became clear that this premise cannot be physically justified and subsequent discussions with Klaus Fredenhagen led to the current `polymer' framework of LQC \cite{abl-lqc} that again leads to singularity resolution with extrinsic curvature taking values in $\mathbb{R}$.}

\subsection{LQC dynamics: The Bounce}
\label{s2.2}	
{Let us now turn to dynamics. Thanks to the space-time foliation tailored to the cosmological symmetries, we are left only with the Hamiltonian constraint $C_H =0$ on the canonical phase space of our FLRW model. This constraint generates the gauge symmetry of global time reparametrizations. In the Dirac \cite{dirac-qm} theory of constrained systems, physical quantum states are obtained by imposing the (adjoint of the) operator constraint $\h{C}_H \Psi_{\rm phy}=0$. At first glance, this step seems to lead one to a `frozen formalism' since each $\Psi_{\rm phy}$ represents an entire quantum history, without any notion of `time-evolution'. However, by locating `good clocks' among dynamical variables, it is often possible to reinterpret $\h{C}_H \Psi_{\rm phy}=0$ as providing `relational' dynamics. In LQC (and also in some investigations of full LQG) one uses a suitable matter field as the clock with respect to which other physical variables evolve (see, e.g., \cite{aps1,Husain_2011,Husain_2012,Artymowski_2013,Giesel-clocks2,Giesel-clocks1}). For the clock we will adhere to the simplest choice that is most commonly used in LQC: a massless Klein-Gordon field $\phi$. 

For simplicity, let us assume that this is the only matter source in our FLRW model. In the quantum theory, it is simplest to let the Hilbert space $\H^{(\phi)}_{\rm LQC}$ be $L^2(\mathbb{R}, \dd \phi)$ as in standard quantum mechanics (although one can also use a `polymer'-Hilbert space as we did for geometry; the resulting physical Hilbert space is the same \cite{as-lqc}}). {On the full Hilbert space $\H_{\rm LQC} = \H_{\rm LQC}^{\rm geo} \otimes \H_{\rm LQC}^{(\phi)}$, the full Hamiltonian constraint $\h{C}_H$ is a sum of a geometrical part $\h{C}^{\rm geo}_H$, and a matter part $\h{C}^{(\phi)}_H$. The geometrical part is given by  $\h{C}^{\rm geo}_H =\epsilon^{ij}{}_{\!k} E^a_i E^b_j F_{ab}^k$ where $F_{ab}^k$ is the curvature of the connection $A^{i}_a$. Using techniques from gauge theories, LQG provides a well-defined procedure to represent curvature as an operator on Hilbert space, in terms of holonomies around closed loops and the area they enclose \cite{thiemann-lqg}. In this construction, one shrinks the loop till the enclosed area equals the area gap $\mathring\Delta$ --the minimum non-zero eigenvalue of the area operator in LQG. The analytical expression of $\mathring\Delta$ is fixed using black hole entropy considerations and its numerical value is $\mathring\Delta \approx 5.17\lp^2$ \cite{abk,mdjl,Meissner:2004ju,as-lqc}. Consequently, the area gap provides a natural ultraviolet cut-off for curvature.} 

With an appropriate choice of factor ordering, the quantum constraint equation $\h{C}_{H} \Psi_{\rm phy} =0$ takes the form \cite{aps1}:
    \begin{equation} \label{Hamconstraint}
    \h{C}_H\, \Psi_{\rm phy} (a, \phi)\, =\,  [-\Theta - \hbar^2\,\frac{\partial^2}{\partial\phi^2}]\,\, \Psi_{\rm phy}(a,\phi)\, =\,0 \, .
    \end{equation}
on $\H_{\rm LQC}$. Here, $\Theta$ is an operator on the quantum geometry Hilbert space $\H_{\rm LQC}^{\rm geo}$ with quite remarkable properties \cite{kl-selfadj,mmo-frw}:
   \begin{enumerate}
    	\item It is a second order \emph{difference} operator. This is in striking contrast with its counterpart in the Wheeler-DeWitt theory, which is a second-order \emph{differential} operator.
    	\item It has a well-defined action on separable Hilbert subspaces of $\mathcal{H}_{\rm{LQC}}^{\rm geo}$. Each of them is spanned by states where the scale factor can only take discrete {\emph{non-zero}} values.
    	\item It is essentially self-adjoint, with an absolutely continuous and non-degenerate spectrum equal to the positive  half of the real line.
    \end{enumerate}
These properties turn out to be key for the resolution of the classical singularity by quantum effects. 

Since $\phi$ is the relational time variable and $\Theta$ is a positive definite self-adjoint operator, (\ref{Hamconstraint}) has the structure of a Klein-Gordon equation  $(\Delta -\partial_t^2 ) \Psi =0$ in Minkowski space, the spatial Laplacian $\Delta$ being replaced by $-\Theta$ and $t$ being replaced by $\phi$. Therefore, following the strategy used in the Klein-Gordon case, one constructs the Hilbert space from `positive-frequency' solutions satisfying\,\, $ i\hbar\, \partial_\phi \Psi_{\rm phy} = \sqrt\Theta\, \Psi_{\rm phy}$\, and introduces the Klein-Gordon type inner product on physical states in which the evolution w.r.t. the relational time $\phi$ is unitary. Thus, the high level of mathematical control over $\Theta$ allows to fully characterize physical states $\Psi_{\rm phy}(a,\phi)$ and define a relational dynamics for them using $\phi$ as the `internal time'. One can then compute the expectation values and dispersions  of physical observables, together with their evolution. {This has been carried out in detail numerically \cite{aps1}, and also analytically in a slightly simpler but exactly soluble model \cite{acs}. 
\bfig
\hskip1cm
\ig[width=0.48\textwidth]{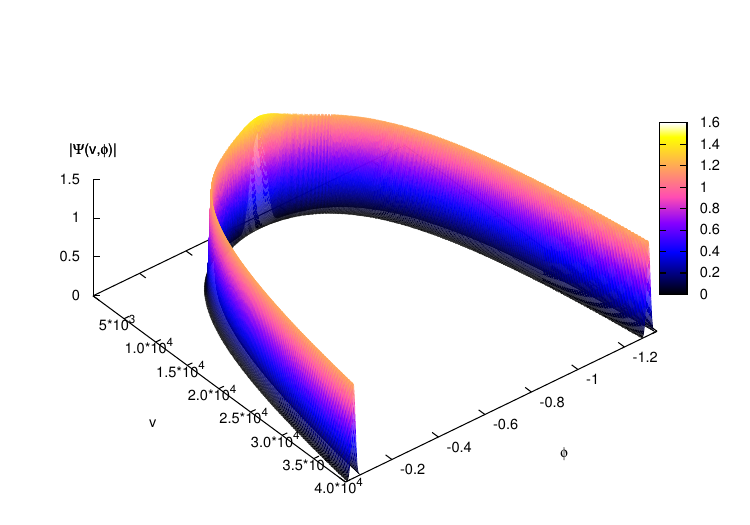}
\hskip1cm
\ig[width=0.4\textwidth]{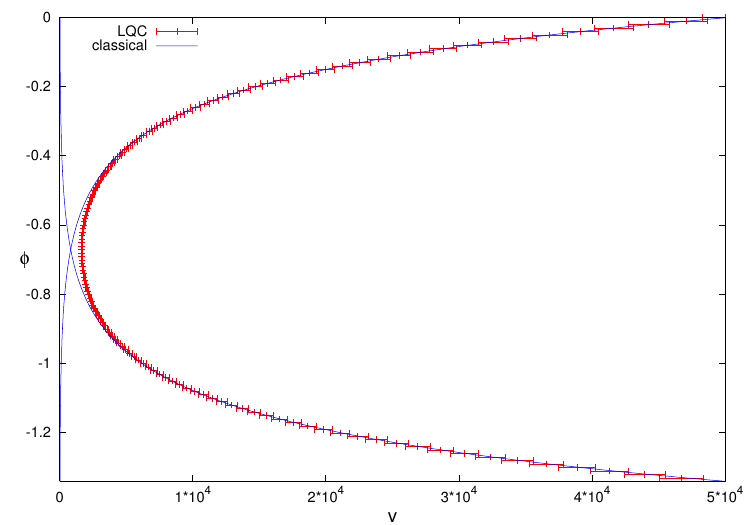}
\caption{\emph{Left Panel}: Absolute value of the wavefunction of a typical Gaussian state in LQC leading to the bouncing behavior of the right. \,\, \emph{Right Panel}: Classical evolution of a variable $v\propto a^3$ in a FLRW model minimally coupled to a massless scalar field $\phi$ (blue), juxtaposed with the LQC expectation values and dispersions (red).\,\, \\(credits: T. Pawlowski)}
\label{bouncefig}
\efig

The scale factor $\h{a}$ is the most interesting geometrical observable in FLRW models since it determines space-time geometry. Therefore, one is led to ask: How do expectation values and fluctuations of $\h{a}$ in physically interesting states change in the cosmic history? A compelling strategy is to focus on} Gaussian states that are highly peaked in both $a$ and its canonical momentum at \emph{late times} and evolve them in the relational time $\phi$. An example of the numerical simulation of such a state is shown in the left column of Fig.~\ref{bouncefig}. {As one would expect, they continue to remain peaked to the future. What is surprising is that the states remain peaked also in the backward-in-time evolution \emph{across the big bounce}.} Their peak follows the trajectory that satisfies an `effective equation' 
    \begin{equation}\label{effectiveLQC}
	\left[\frac{\dot{a}(t)}{{a(t)}}\right]^2=\frac{8\pi G}{3}\rho(t)\left[1-\frac{\rho(t)}{\rho_{\mathrm{max}}}\right],\qquad \rho(t)=\frac{C^2}{2a^6(t)},
    \end{equation}
where $C$ is a real constant that depends on the choice of state and $t$ is the proper time given by {\smash{$\dd t = (a^3/C )\,\dd \phi$}}. {The quantum corrections are captured in {\smash{$\rho_{\rm{max}}\, =\,18\pi\,\mathring\Delta^{-3}\lpl^6\,\rhopl$,}\, where $\lpl$ and $\rhopl$ denote the Planck length and the Planck density and, as before, $\mathring\Delta$ is the area gap of LQG.} Since $\mathring\Delta \approx 5.17 \lp^2$, we have $\rho_{\rm{max}}\approx 0.41\,\rhopl$. In the classical limit $\rhopl$ diverges whence $\rho_{\rm max}$ also diverges and (\ref{effectiveLQC}) reduces to the standard Friedmann equation of classical GR.}  $\rho_{\rm max}$ is `universal' in the sense that it is \emph{independent} of the choice of the {sharply peaked} state $\Psi_{\rm phy}$ used. 
{The Raychaudhuri equation also receives corrections due to $\rho_{\rm max}$. As in classical general relativity, together, the Friedmann and Raychaudhuri equations determine the evolution of matter, in our case the scalar field $\phi$. Interestingly, modifications of the two equations satisfied by the scale factor are such that the Klein-Gordon equation of $\phi$  remains unaffected.}

Finally, note that the effective equation (\ref{effectiveLQC}) is not just a phenomenological observation: it was derived systematically \cite{Willis2004,taveras-lqc,as-lqc} using a framework that recasts quantum mechanics in the language of symplectic geometry so that the  Schr\"odinger evolution is realized as a Hamiltonian flow on a phase space \cite{AshtekarSchilling1999}. Note also that the term \emph{effective} is used in a different sense than in `effective field theories': in LQC one does \emph{not} integrate out ultraviolet modes beyond a cutoff. Eq. (\ref{effectiveLQC}) is effective in the sense that it tracks the trajectory followed by the peak of $\Psi_{\rm phy}$, ignoring the fluctuations encoded in the width of the wave packet. (But, for completeness, it has also been extended to widely-spread Gaussian states by adding appropriate corrections to account for the large quantum fluctuations in them \cite{ag-effective}.)

The evolution equation 4 implies that the energy density $\rho(t)$ has a maximum value, $\rho_{\rm{max}}$. When this value is reached, the Hubble rate vanishes and the scale factor reaches a non-zero minimum. This is a turning point where the universe transitions from a contracting to an expanding stage, thus avoiding the big bang singularity. In this way, the evolution of sharply peaked-Gaussian states in LQC explicitly leads to a bounce. 
The occurrence of this phenomenon can be traced back to the discreteness of the spatial geometry, reflected in the LQC representation of the geometric part $\Theta$ of the Hamiltonian constraint \cite{aps1,mmo-frw}.
	
We will conclude with a few remarks that further establish the robustness of the LQC bounce.
    \begin{enumerate}
	\item It is possible to define a self-adjoint operator representing the energy density of the universe. Its construction requires borrowing techniques from LQG to properly define an inverse operator for the scale factor \cite{THIEMANN1996257}. On the physical Hilbert space, this operator is {\emph {bounded from above}} \cite{acs}. {Thus, in sharp contrast to classical GR and the Wheeler-DeWitt theory \cite{aps1}, energy density never diverges; it has a finite, Planck scale upper bound.}  
	\item In the Wheeler-DeWitt theory, one can similarly define a physical Hilbert space and a relational notion of dynamics. In this case, the counterpart of $\Theta$ is a second-order \emph{differential} operator in the scale factor. It also has an absolutely continuous and positive spectrum, but it displays double degeneracy: There exist two independent states for each eigenvalue. This poses a technical problem for the expectation value of the scale factor: If it is well-defined initially, then it necessarily becomes ill-defined under evolution \cite{Varadarajan_2009,Kaminski:2019tqo}. Quite remarkably, the discreteness of the spatial geometry in LQC leads one to the operator $\Theta$ and its domain such that the degeneracy collapses, thus avoiding the aforementioned obstruction \cite{volumeben}.
	\item Numerical studies show that the bounce persists when non-Gaussian states are considered, even if they appear to lack semiclassical properties \cite{dgs-numerical}. Effective equations of the form (\ref{effectiveLQC}) continue to capture all qualitative aspects of the evolution in these more general cases. The most important change is that the maximum value for the energy density at which the bounce occurs typically becomes smaller \cite{ag-effective}.
	\item Using effective equations it has been shown that \emph{all strong curvature singularities} are resolved in {full homogeneous isotropic LQC, beyond the simple model discussed above} \cite{singh-singularities}. In addition to the familiar big bang and big-crunch, {more general singularities}, such as big-rip (where the scale factor can blow up at a finite time with a similar behavior for density and pressure) and sudden-death (where curvature and its derivatives diverge at a finite value of the scale factor) singularities are successfully resolved in LQC.
	\item{Finally, note that the singularity resolution is a direct consequence of modifications of Einstein dynamics by quantum geometry effects that dominate the Planck regime. In contrast to other proposals, additional inputs are not needed: one does not need matter that violates energy conditions  already classically (or branes with negative tensions), nor additional input such as the Hartle-Hawking no-boundary proposal. Also, additional conditions are needed in some other approaches  --such as the string-theory inspired pre-big-bang scenario, or the Ekpyrotic paradigm-- to connect the pre-big-bang branch to the post-big-bang one because of loss of regularity across the big-bang in evolution equations. In LQC, evolution is smooth across the bounce.}
\end{enumerate}

\subsection{Beyond the paradigmatic example}
\label{s2.3}
The success of LQC in providing a quantum description of cosmological spacetimes free of singularities goes well beyond the  simplest but paradigmatic example {discussed so far. In this subsection we will} provide an overview of these generalizations.
	
1. {\emph{Inclusion of spatial curvature:} Observationally, data from the Planck satellite has shown that there is strong evidence that the large-scale structure of our universe is modeled very well by a spatially flat FLRW space-time \cite{EfstathiouGratton2020}. So far, our discussion has been focused on this case. However, there has also been some interest in closed FLRW models where the spatial slices have positive scalar curvature and $S^3$ topology (see, e.g., \cite{Di_Valentino_2019}). Results  summarized in section \ref{s2.2} have been extended to this case.} The LQC strategy is directly applicable. The only difference is that the gravitational part of the Hamiltonian constraint acquires additional terms related to the spatial curvature. These change the mathematical properties of the corresponding operator (its spectrum becomes discrete), complicating the dynamical analysis \cite{skl-closed}. {But the operator is again positive and essentially self-adjoint.} Careful numerical studies have shown that both the big bang and big-crunch classical singularities are replaced by a bounce in the same sense as in the {spatially} flat case \cite{apsv-closed}. Furthermore, the peak trajectories show a recollapse that happens at the same density as in classical closed universes, reinforcing the consistency between LQC and GR at low curvatures. {Finally, open FLRW models with negative spatial curvature have also been analyzed  \cite{Vandersloot_2007,szulc_2007}. The main conclusions, including the resolution of the big bang singularity by a big bounce extend to these space-times as well.}
   	
2. {\emph{Inclusion of $\Lambda$:} A second extension is the incorporation of a cosmological constant $\Lambda$ in the spatially flat FLRW model. For both signs of $\Lambda$,} the quantization steps are exactly the same as in the paradigmatic example. Again, the only difference is that the Hamiltonian constraint operator has an additional term, now proportional to $a^3\Lambda$. While this complicates its mathematical properties, as in the closed FLRW models  {these issues are again fully controlled in the $\Lambda<0$ case.} Numerical work shows a cyclic bouncing scenario qualitatively similar to the closed case \cite{bp-lambda}. On the other hand, the physically more relevant case with $\Lambda>0$ brings to the forefront a new mathematical complication \cite{kp-lambda}: The Hamiltonian operator that replaces $\Theta$ is symmetric but fails to be essentially self-adjoint in this case, and its spectral properties depend on the particular self-adjoint extension chosen for it. {However, high precision numerical simulations  \cite{ap-lambda} show that: (i) The big bang is replaced by a big bounce \emph{irrespective} of the choice of the self-adjoint extension, and furthermore, (ii) the quantum evolution is surprisingly insensitive to this choice.  Property (ii) appears to be related to certain features of dynamical trajectories in the classical phase space, and led to the suggestion that it may be shared by a large class of systems in which classical dynamics shares these features.} Robustness of the bounce was also established analytically \cite{mn-lambda} using perturbative methods for the physically interesting case of FLRW models in which $\Lambda$ is much smaller than the Planck scale. {Finally, in contrast with the Wheeler-DeWitt theory, in LQC a non-trivial quantum theory exists only when the cosmological constant $\Lambda$ is less than a critical Planckian (positive) value \cite{ap-lambda}.}

3. {\emph{Inclusion of potentials $V(\phi)$:} The first two extensions retained the massless scalar field as the matter source because it provides a global notion of internal or relative time variable. The inflationary (and several other) approaches to the dynamics of the very early universe also use a scalar field as the matter source, but with rather non-trivial potentials $V(\phi)$. Incorporation of these potentials in LQC is conceptually non-trivial because $\phi$ no longer serves as a \emph{global} clock. Relational time can be introduced in `patches' e.g. during the slow roll phase, and one then has to ensure consistency between these patches. There are also several technical non-trivialities arising from the fact that the Hamiltonian operator that replaces $\sqrt\Theta$ now depends on the intrinsic time $\phi$. (See \cite{as-lqc} for a summary of both types of difficulties.) But for a quadratic potential $m^2\phi^2$ preliminary numerical analysis  \cite{tp-ps-personal} of the evolution of the quantum state $\Psi_{\rm phy}$} showed that the bounce persists. There is also a complete investigation of Higgs-inflation which features a non-minimally coupled scalar field (but using a different matter field as a clock) which showed that the singularity resolution is robust \cite{Artymowski_2013}. 

{However, in LQC, the bulk of the detailed work on inflation has been carried out using effective equations that include various, commonly used potentials. First,  comprehensive investigations for the $m^2\phi^2$ potential provided full details of pre-inflationary dynamical phases of space-time geometry and enabled one to address a conceptually important issue on which there had been considerable debate in the cosmology literature: likelihood of inflation. Within classical general relativity there were arguments saying that inflation with an adequate number of e-folds is extremely likely \cite{KofmanLindeMukhanov2002}, while others argued that the probability is suppressed by a factor of $10^{-85}$ \cite{GibbonsTurok2008}! LQC researchers pointed out that these dramatically opposite views come about because there is an intrinsic gauge ambiguity in the measure used to compute these probabilities. It arises because in general relativity there is no natural time at which to specify initial conditions. In LQC the bounce time provides a natural and canonical choice and then the probability can be calculated unambiguously: Probability of \emph{not} achieving at least 55 e-folds is \emph{less than} $3\times10^{-6}$. (See, e.g., \cite{Ashtekar_2010,Ashtekar_2011,Corichi_2011,Corichi_2014,Corichi_2014}). A subsequent systematic analysis showed that the qualitative features of this analysis persist in LQC for a large family of potentials \cite{Bhardwaj_2019}.}

4. {\emph{Inclusion of anisotropies:}} The LQC framework has also been used to study the quantum behavior of anisotropic cosmologies. Among them, the most studied examples are the Bianchi I vacuum spacetimes (discussed in \ref{a2}). These admit homogeneous hypersurfaces $\Sigma$ that are flat. However, each of the three orthogonal directions adapted to homogeneity can expand at a different rate in time. {Kinematical considerations --including the uniqueness results of the representation \cite{ac-uniqueness,eht-uniqueness}-- extend directly to this case.}  

As before one can choose a representation in which states have well-defined values of the three scale factors, while their rate of variation is only defined in a non-local way through its holonomies \cite{chiou-b1,mmp-b1}. {There is also a consensus on choices that go into the definition of the Hamiltonian constraint \cite{awe-b1}.} Although the expression of the operator is much more complicated than in the isotropic case, the physical Hilbert space can be fully characterized \cite{hybrid1}, and the quantum relational dynamics of its states has been  studied numerically \cite{djms-b1}. In particular, the classical singularity is again replaced by a bounce. Furthermore, the dynamics of highly peaked states can be approximated by a set of effective equations that modify the classical ones in the high-curvature regime \cite{chiou-b1eff,guptsingh-b1}. {Finally, Bianchi II and Bianchi IX models have also been investigated \cite{AWE_BII,Wilson_Ewing_2010,BIX-singh}. {The evolution of physical quantum states shows that the big bang singularity is again resolved and the analysis of effective equations shows that it is replaced by a quantum bounce.} Furthermore, there are interesting transitions between the Kasner exponents at the bounce \cite{guptsingh-b1,Wilson_Ewing_2019,Blackmore_2023}.}
	
5. {{\emph{Inclusion of inhomogeneities:}} Over a decade ago, the high degree of control over the quantization of spatially homogeneous models in LQC motivated the community to embark on the next and much more ambitious step: inclusion of inhomogeneities.
 
The testbed for this development is a Gowdy space-time with linear polarization and three-torus spatial topology. After a partial gauge fixing, the phase space of this model reduces to that of a Bianchi I spacetime containing a linearly polarized gravitational wave, {which can be cast as a free scalar field propagating in a fixed but non-stationary background} \cite{hybrid}. This structure motivated a {\emph{hybrid}} strategy for its quantization: LQC techniques were employed to represent the Bianchi I degrees of freedom, and a suitable Fock quantization was used for the gravitational wave.} Remarkably, this hybrid quantization of the system, including a characterization of the physical Hilbert space, could be completed \cite{hybrid2,hybrid3}. {It turns out that the Hamiltonian constraint operator once again decouples the state corresponding to the classical singularity from the rest of the kinematic states. This, together with studies of the effective equations of the model \cite{hybrid7}, strongly points towards an avoidance of the singularity in this case as well. Moreover,} approximation methods can be developed to simplify its quantum dynamics and relate it to that of a homogeneous and isotropic universe \cite{hybrid4,hybrid5,hybrid6}. The hybrid strategy underlying this work paved the way to investigations of primordial fluctuations in the very early universe. 

\subsection{Modified LQCs}
\label{s2.4}	
As discussed in section \ref{s2.1}, in spatially flat LQC the cosmological symmetries make it possible to simplify the gravitational Hamiltonian and write it exclusively in terms of the curvature of the connection $A_a^i$. The situation is significantly more complicated in full GR. There, this Hamiltonian can be written as a sum $H_E+H_L$, where $H_E$ is the only term that would survive if spacetime had Euclidean signature, and thus $H_L$ is called the Lorentzian contribution. 
	
The curvature of the connection appears only in $H_E$. On the other hand, $H_L$ depends on the extrinsic curvature $K_a^i$ of the Cauchy hypersurfaces $\Sigma$. This field is related to the connection via $A_a^i=\Gamma_a^i+\gamma K_a^i$, where $\Gamma_a^i$ is the spin connection of the triad $e^a_i$ on $\Sigma$ and $\gamma$ is the so-called Barbero-Immirzi parameter of LQG \cite{al-lqg,Rovelli2004LQG,thiemann-lqg,ab-lqg}. ($\gamma$ is proportional to the area gap:  $\mathring\Delta=4\sqrt{3}\pi\gamma\lp^2$.) Since in the basic holonomy-flux algebra of this theory $K_a^i$ appears only via holonomies of $A^i_a$, the quantum representation of $H_L$ has to be constructed {\emph{a posteriori}}. This has been traditionally done using classical Poisson-bracket identities (for details, see e.g. \cite{thiemann-lqg,THIEMANN1996257}).
	
Spatially flat LQC can bypass the issue above because, after the symmetry reduction, $H_L$ turns out to be proportional to $H_E$. Thus, now an additional prescription is not needed to quantize the Lorentzian part of the Hamiltonian. Nonetheless, over the last years there has been interest in exploring alternative quantization schemes  for LQC that are closer to the strategy followed in the full theory. Apart from the academic relevance of these recent lines of research, they are important in order to test the robustness of the predictions of LQC. Specifically, two possibilities have been explored:
	 \begin{enumerate}
    \item The first possibility follows closely the strategy traditionally introduced in LQG: In general scenarios, the extrinsic curvature $K^i_a$ can be written as a double Poisson bracket involving holonomies of $A_a^i$, the Euclidean Hamiltonian $H_E$, and the physical volume of (a fiducial cell of) $\Sigma$. These brackets become commutators upon quantization. The procedure can be directly applied to cosmology to obtain a quantum operator for $H_L$ which is {no longer proportional to} $H_E$ \cite{dlp-mLQC2letter}.
	 \item The second possibility is based on the observation that, when the spatial sections are flat, the simplest choices of $\SU(2)$ gauge make the spin connection $\Gamma^i_a$ vanish identically. Then, one can {replace}  $K^i_a$ by $\gamma^{-1}A^i_a$ in the Lorentzian Hamiltonian, and quantize the latter using holonomies along the minimal edges \cite{mLQC1}.
	 
	 \end{enumerate}
 
 The two alternative routes above are often called mLQC-I and mLQC-II, respectively (``m" standing for modified). 
 They have been analyzed in detail in the isotropic case with a massless scalar field, from a fully quantum perspective \cite{dlp-mLQC2,mgq-mLQC2,kp-mLQC2} as well as via effective equations \cite{mLQC1,dlp-mLQC2}. In both scenarios, the big bang singularity is avoided by means of a bounce occurring at a value for energy density that differs slightly from $\rho_{\rm max}$, the maximum value for the energy density in standard LQC:
 \begin{equation}\label{rhom}
 \tilde\rho^{\,\mathrm I}_{\rm max}\,=\,\frac{1}{4(1+\gamma^2)}\,\rho_{\rm max} \quad {\rm and}\quad 
 \tilde\rho^{\,{\mathrm{II}}}_{\rm max}\,=\,{4(1+\gamma^2)}\,\rho_{\rm max}
 \end{equation}
The qualitative behavior of the bounce, however, is remarkably different in mLQC-I: It connects a contracting de Sitter universe to the past with the classical cosmological solution to the future. Observational implications of mLQC are discussed in section \ref{s5.3}.

\section{Quantum Fields in the Early Universe}
\label{s3} 

Up until the 1980s, the Bianchi IX, `mixmaster' dynamics was often used to argue that dynamics of the early universe would be very complicated with irregularities at all scales, caused by the decoupling of points as the big bang is approached \cite{Misner1,BKL}. However, results of the subsequent satellite missions --COBE, WMAP and PLANCK-- turned out to be consistent with the assumption that the early universe is extraordinarily simple: it is well described by linear perturbations on a FLRW background. However, in this description cosmological perturbations are represented \emph{not} by classical fields --as was assumed in the 1980s-- but by \emph{quantum fields} propagating on a FLRW background, as discussed in sections \ref{s4} and \ref{s5}. As a first step, in section \ref{s3.1} we begin by recalling the basic mathematical structure of the quantum theory of test Klein-Gordon fields in FLRW space-times. While this framework can be used for cosmological perturbations during inflation, it becomes inadequate in the Planck regime near the bounce where, as we saw in section \ref{s2}, the classical metric $g_{ab}$ has to be replaced by a quantum state $\Psi$, representing probability amplitudes for various FLRW geometries. Rather surprisingly, one can extend the standard description to encompass quantum fields propagating on these  background \emph{quantum geometries} \cite{akl}. In the second sub-section, \ref{s3.2}, we will summarize this extension.

\subsection{Quantum fields on FLRW backgrounds}
\label{s3.1} 

Let us begin with a test, massive Klein-Gordon field $(\Box - m^2)\varphi =0$ in a spatially flat ($k=0$) FLRW space-time. The theory of cosmological perturbations simplifies if one uses conformal time $\eta$. Then the metric is given by $g_{ab}\dd x^a \dd x^b = a^{2}(\eta)\, (-\dd \eta^{2} + \dd \vec{x}^{2})$. The quantum field $\h\varphi$ can be expanded using a spatial Fourier transform in terms of creation and annihilation operators:
\be \label{fo}
\h\varphi(\vx,\eta) = \frac{1}{(2\pi)^3}\, \int \rmd^3 k\, [e_{k}(\eta) \h{A}(\vk)\, + \, e^{\star}_{k}(\eta) \h{A}^{\dag}(-\vk) ]\,\, e^{i\vk\cdot\vx} \, \ee
with $k = |\vec{k}|$. (Because of isotropy, the basis functions depend only on $k$.) Here, $e_{k}(\eta)$ constitutes the analog of the  `positive frequency' basis in Minkowski spaces, now subject to the evolution equation 
\be \label{e1}
e^{\prime\prime}_{k} + (2a^{\prime}/a)(\eta)\,\, e^{\prime}_{k} (\eta) + (k^{2} + m^{2} a^{2}(\eta)) \, e_{k}(\eta) =0\, ,\ee
and the normalization condition 
\be \label{e2}
 a^{2}(\eta)\, \big( e_{k}e^{\star\prime}_{k} - e^{\prime}_{k} e^{\star}_{k}\big)(\eta) = i\, , \ee
where the prime denotes the derivative with respect to $\eta$. (If (\ref{e2}) is satisfied at one time, it remains satisfied for all times.) The annihilation and creation operators $\h{A}_{\vk}$ and $\h{A}^{\dag}_{\vk}$ satisfy the standard commutation relations
\be [\h{A}({\vk_{1}}),\, \h{A}^{\dag}({\vk_{2}})]\, = \, \hbar\, (2\pi)^3\,\delta (\vk_{1},\vk_{2})\, . \ee
One defines $|0\rangle_{\{e_k\}}$ as the state annihilated by all $\h{A}_{\vk}$ and generates the Hilbert space $\He$ of quantum states by repeatedly operating on it by creation operators. We have used the suffix $\{e_k\}$ to emphasize the fact that this construction depends on the choice of a `positive frequency' basis $\{e_{k}\}$. For spatially closed and open universes, the situation is parallel: the plane waves $e^{i\vec{k}\cdot\vec{x}}$ are replaced by eigenfunctions of $(\Delta_{(K)} - K)$ where $K$ is the (constant) scalar curvature of the spatial slice.

Finiteness of the expectation values of the stress-energy tensor $\hat{T}_{ab}(\vx,\eta)$ on (a dense sub-space of) $\He$ is guaranteed if the basis functions $e_{k}(\eta)$ approach the Minkowski basis functions at an appropriate rate in the \emph{ultraviolet}. (Technically, the basis has to be \emph{adiabatic to order 4} \cite{ParkerFulling1974,sf-book}; the physical dimension of stress-energy. For a succinct summary, see section VI of \cite{aan2}). But there is still infinite dimensional freedom in the choice of the basis. Therefore notions such as `particle number' have an intrinsic ambiguity. However, using an adiabatic regularization one can unambiguously calculate expectation values of physical observables, such as the power spectrum and energy density, on (a dense subspace of) states in $\He$ for any given adiabatic basis $\{e_k\}$.

But the answers depend on the choice of the vacuum $|0\rangle_{\{e_k\}}$. Even if we demand that the vacuum be a Hadamard state --so that its ultraviolet behavior makes it adiabatic to all orders-- one is still left with infinite dimensional freedom. It can be eliminated in de Sitter space-time that has the maximum possible number of isometries (just as Minkowski space does) by demanding that the vacuum be invariant under this full isometry group. This requirement singles out a unique state --the Bunch-Davies vacuum $|0\rangle_{\rm BD}$ \cite{BunchDavies1978}. In this case, the basis is given in terms of Hankel functions of the first kind: $e_k(\eta) = \f{\sqrt{\pi}}{2}\, H(-\eta)^{\f{3}{2}}\, e^{i\pi(\nu/2 + 1/4)}\, H_\nu^{(1)}(-k\eta)$ where $\nu^2 = \f{9}{4} - \f{m^2}{H^2}$ and $H$ is the Hubble constant of the de Sitter space-time. In inflationary scenarios, the background FLRW metric is sourced by a scalar field $\phi$ --the inflaton--  which rolls down a suitable potential in the early universe for a very brief period, but causing a near exponential growth in the scale factor in proper time. Therefore, the space-time metric is `near-de Sitter' during this period, with a slowly varying $H$. In standard inflation, one assumes that the quantum fields representing cosmological perturbations are in the B-D vacuum at time $t_{\star}$ corresponding to the `onset' of inflation, and calculates various observable power spectra using this state. Because CMB missions have made different choices for the pivot mode $k_\star$, there is an ambiguity in the definition of $t_{\star}$ which descends to an ambiguity in the definition of the quantum state used in these calculations. Although this uncertainty \emph{is conceptually important}, in practice it has negligible effect because the universe undergoes (at least) 55 e-folds of expansion during subsequent inflation, whence the ambiguity in primordial power spectra at the end of inflation is negligible.

However, even in inflationary scenarios, the space-time geometry is very different from the near-de Sitter metric in the Planck regime after the big-bang. Similarly near the big bounce of LQC \cite{Agullo-Handbook} (or, near its `matter-bounce' version \cite{WE-matterbounce}), dynamics is very different from that during slow-roll. Therefore, one needs new guidelines to choose the initial state. {This issue is discussed in section \ref{s4.2}.}

\subsection{Quantum fields on quantum geometries}
\label{s3.2} 

As discussed in section \ref{s2}, the big bang singularity could be resolved because quantum geometry effects are very strong in the Planck regime. Therefore for a physically adequate treatment of cosmological perturbations one has to go beyond the quantum field theory on classical FLRW geometries discussed above. Indeed, in LQC one does not have a background metric $g_{ab}$ labelled by a single scale factor $a(\eta)$; one only has a probability amplitude $\Psi_{\rm phy} (a, \phi)$ for various scale factors at any given internal/relational time $\phi$. Therefore, we are led to ask: How do quantum fields $\h\varphi$ propagate on quantum geometries represented by $\Psi_{\rm phy} (a, \phi)$? At first sight this task seems formidable and indeed in full LQG it remains intractable. But in LQC there is a detailed understanding of quantum states $\Psi_{\rm phy} (a, \phi)$ and their dynamics all the way across the bounce through the Planck regime. Therefore, one can use their properties to simplify the task.

First, as we saw in section \ref{s2.2}, we can restrict ourselves to sharply peaked Gaussian states $\Psi_{\rm phy}$ of the background quantum geometry satisfying\, $i\hbar\,\partial_\phi\, \Psi_{\rm phy}(a,\phi) = \sqrt{\Theta}\, \Psi(a,\phi) \equiv \h{H}_{\circ} \Psi_{\rm phy}(a,\phi)$. Their peak follows effective trajectories that undergo a bounce. Second, our primary interest is in the test quantum field $\h\varphi$ that will represent cosmological perturbations and, as discussed in section \ref{s4}, classically the scalar perturbations satisfy the equation $\big(\Box - \U/a^2 \big) \varphi =0$\, where as before $\Box$ refers to the background FLRW metric, while $\U$ is constructed from the inflationary potential and the background FLRW solution (see, e.g., \cite{Weinberg2008,aan3}).
So let us now consider this more general equation in place of the Klein Gordon. Since we are interested in \emph{test} quantum fields $\h\varphi$, we can ignore the back reaction of $\h\varphi$ on the quantum geometry. Therefore we can assume that the total quantum state $\Psi$ of geometry and the test scalar field is a tensor product  $\Psi = \Psi_{\rm phy}  \otimes \psi$, where $\psi$ is the quantum state of $\h\varphi$. Because $\Psi_{\rm phy}$ is sharply peaked and the back-reaction of $\h\varphi$ on $\Psi_{\rm phy}$ can be neglected, a surprising simplification occurs \cite{akl}: the evolution of $\h\varphi$ is \emph{indistinguishable} from that of the quantum field $\widehat{\t\varphi}$ satisfying\, {$({\widetilde\Box} + \t\U/\t a^2)\,\widehat{\tilde\varphi} = 0$}\, on a smooth FLRW background with a `dressed metric' $\t{g}_{ab}$ given by  
\be \label{gtilde} {\t{g}}_{ab} {\dd}x^a {\dd}x^b \equiv {\dd}\t{s}^2 =
\tilde{a}^{2} (-{\dd}\t{\eta}^{2}\, + \,  {\dd}{\vec{x}^2} )\, \ee
with
\be \label{atilde} 
 \tilde{a}^4 = \f{\langle \hat{H_\circ}^{-\f{1}{2}}\,
\hat{a}^4(\phi)\, \hat{H}_\circ^{-\f{1}{2}}\rangle}{\langle \hat{H_\circ}^{-1}\rangle}\qquad {\rm and} \qquad
{\dd}\tilde{\eta} = {\langle \h{H_\circ}^{-1}\rangle\, \t{a}^2}\, {\dd}\phi\, \ee
and a `dressed potential' $\t{\U}(\phi)$ given by
\be \label{Utilde} \t{\U}(\phi) = \f{\langle \h{H_\circ}^{-\f{1}{2}}\,
\h{a}^2(\phi)\, {{\h\U}(\phi)}\, \h{a}^2(\phi)\, \h{H_\circ}^{-\f{1}{2}}
\rangle}{\langle \hat{H_\circ}^{-\f{1}{2}}\, \hat{a}^4(\phi)\,
\hat{H_\circ}^{-\f{1}{2}}\rangle}\,\,\, . \ee
The expectation values refer to the state $\Psi_{\rm phy}$ of background quantum geometry. Note, however, that there is the usual factor ordering ambiguity in the product of operators whose expectation values define $\t{\eta}, \t{a}$ and $\t{\U}$. For concreteness, we have displayed the  symmetric choice made in \cite{ags,aan3}. Another choice, motivated by the Hamiltonian perspective in `hybrid LQC' \cite{hyb-inf1,hyb-inf2,hyb-inf3,hyb-inf4,hyb-inf5} is discussed in \ref{a1}. However, for sharply peaked states changes in the predictions for power spectra are negligible.}

The adjective `dressed' refers to the fact that $\t{g}_{ab}$ and $\t\U$ encode $\hbar$-dependent quantum corrections to their classical analogs. The `dressing' is sensitive not only to the expectation values of $\h{a}$ and $\h{H}_\circ$, but also to specific quantum fluctuations of certain observables constructed from them in the quantum gravity state $\Psi_{\rm phy}$. This behavior is similar to that of an electron placed in a laser beam. The quantum state of the beam is a coherent state sharply peaked on certain classical electric and magnetic fields $\vec{E}_{\circ}$ and $\vec{B}_{\circ}$. To first order, dynamics of the electron wave function is determined by these classical fields. But a more accurate treatment has to take into account the effect also quantum fluctuations of the electric and magnetic fields on the electron wave function.

Still, it seems quite surprising that one can replace the quantum geometry state $\Psi_{\rm phy}$ by a smooth metric $\t{g}_{ab}$ in this investigation. But a simple analogy	brings out the underlying physics. Consider propagation of light in a medium such as water. In the full quantum description, individual photons interact with the water molecules. However, the key features of propagation can be accounted for simply by computing a few macroscopic parameters --such as the refractive index and birefringence-- that can be extracted from the quantum state of water molecules. Other details of the quantum state are not important. Our test field plays the role of light, and  our quantum geometry, of water molecules. To determine the propagation of $\h{\varphi}$, one needs to extract only $\t{a},\, \t{\eta}$ and\, $\t\U$\, from the quantum state $\Psi(a,\phi)$. The rest of the very rich information of quantum geometry it contains is not directly relevant. {It is clear from the form of equations (\ref{atilde}) and (\ref{Utilde}) that the expressions of the dressed metric and the dressed potential could not have been guessed a priori. They result from explicit, detailed calculations. 

Finally, there is a natural strategy to check the validity of the test field approximation. After computing the dressed metric $\t{g}_{ab}$ one restricts oneself to physically motivated states $\t\psi$ of the field $\widehat{\tilde{\varphi}}$ that are adiabatic to 4th order, calculates the stress-energy tensor $\langle \hat{T}_{ab}^{(\hat{\tilde{\varphi}})} \rangle$,  and checks if it is much smaller than the Einstein tensor of $\t{g}_{ab}$. If this is the case, the approximation is self-consistent. This is the strategy followed in the computations underlying observational predictions discussed in section \ref{s5}.}

\section{Cosmological Perturbations in the Early Universe}
\label{s4} 

{As pointed out in section \ref{s3}, to account for the CMB observations, it suffices to consider linear quantum fields propagating on a FLRW background. In section \ref{s4.1} we summarize the basics of the classical theory of cosmological perturbations (for details see, e.g., \cite{Baumann:2022mni}). They serve as the point of departure for the quantum theory discussed in section \ref{s4.2}. In the standard approach, since one restricts oneself to the future of the `onset' of inflation one can safely use quantum field theory on a classical FLRW background \cite{Weinberg2008}. However this treatment is inadequate for the evolution of the perturbations between the big-bounce and the `onset' where one encounters the Planck regime. Therefore our discussion will go beyond the standard treatment. We will discuss strategies that have been used to incorporate the quantum nature of geometry a la LQG. However, to keep the discussion focused, in this section we will only consider FLRW quantum geometries. Incorporation of anisotropies can be found in \ref{a2}. }

\subsection{Perturbations on classical FLRW backgrounds}
\label{s4.1}

Let us consider a fixed flat FLRW spacetime with a minimally coupled scalar field $\phi$ with potential $V(\phi)$. We will work with the phase space framework \cite{aan2,Langlois1994,hyb-inf5}. The configuration variables are the perturbed metric $\delta h_{ab} (\vec x)$ and the perturbed inflaton $\delta \phi(\vec x)$ on the 3-manifold $\Sigma$ equipped with a flat metric. Their conjugate momenta are denoted by  $\delta \pi_{ab}(\vec x)$ and $\delta \pi_\phi(\vec x)$ respectively. {We will assume that these fields belong to the Schwartz space of rapidly decreasing functions. Then their Fourier transforms are guaranteed to be in the Schwartz space. Therefore all spatial integrals converge both in the physical and momentum space.} The metric perturbation $\delta h_{ab} (\vec x)$ has six degrees of freedom that can be classified using their transformation behavior under rotations: two are scalar, two vector, and two tensor. Concretely, denoting the Fourier transforms by a tilde, we have:
\be \label{eq:dh-to-gamma}
\delta \tilde h_{ij}(\vec{k})=\sum_{n=1}^{6}  h_n(\vec{k}) \,  \mathfrak{e}^{{(n)}}_{ij}(\hat k)\,, \hspace{1cm} \delta \tilde \pi^{ij}(\vec{k})=\sum_{n=1}^{6}  \pi_n(\vec{k}) \,  \mathfrak{e}_{{(n)}}^{ij} (\hat k)\, ,  \ee
where the {`kinematic' tensor fields $\mathfrak{e}^{ij}_{(n)}(\vec{k})$ in the momentum space have the following transformation properties under rotations around the origin:}
\begin{equation*} \hskip-1.7cm
 \mathfrak{e}^{{(1)}}_{ij}\, =\, {\textstyle{ \frac{1}{\sqrt{3}}}}\,\mathring{h}_{ij}, \quad {\rm and}\quad  \mathfrak{e}^{(2)}_{ij}\, =\,{\textstyle{\sqrt{\frac{3}{2}}} }\,\Big(\hat{ k}_i\,\hat{ k}_j - \frac{\mathring{h}_{ij}}{3}\Big) \quad \hbox{\rm{transform as scalars}}; 
\end{equation*}
\begin{equation*} \hskip-1.7cm
   \mathfrak{e}^{(3)}_{ij}\, \, {\textstyle{\frac{1}{\sqrt{2}}}}\, \Big(\, \hat{ k}_i\, \hat x_j\, +\, \hat{ k}_j\, \hat x_i \,\Big),\quad {\rm and}\quad \mathfrak{e}^{(4)}_{ij}\, =\,{\textstyle{\frac{1}{\sqrt{2}} }}\,\, \Big(\, \hat{ k}_i\, \hat y_j\, +\, \hat{ k}_j\, \hat y_i \,\Big)\,\, \hbox{\rm{transform as vectors;}}
 \end{equation*}
\begin{equation*} \hskip-1.7cm
  \mathfrak{e}^{(5)}_{ij}\, = \, {\textstyle{\frac{1}{\sqrt{2}} }}\, \Big(\, \hat x_i\, \hat x_j\, -\, \hat y_i\, \hat y_j \,\Big), \quad {\rm and}\quad \mathfrak{e}^{(6)}_{ij}\, =\,{\textstyle{\frac{1}{\sqrt{2}} }}\, \Big(\, \hat x_i\, \hat y_j\, +\, \hat x_j\, \hat y_i \,\Big)\,\, \hbox{\rm{transform as tensors.}}
\end{equation*}
Here, $\mathring{h}_{ab}$ is the background 3-metric, and  $\hat{k}$ the unit radial vector along $\vec{k}$ that, together with $\hat{x}$ and  $\hat{y}$, forms an orthonormal triad (with orientation $\hat x \times \hat y=\hat k$). Let us introduce the notation
\begin{equation*} 
h_0 := {\scriptstyle{\sqrt{4\kappa} }}\  \delta \tilde\phi(\vec k), \qquad {\rm and} \qquad \pi_0 := {\textstyle{\f{1}{\sqrt{4\kappa}}}}\,  \delta \tilde \pi_\phi(\vec k),
\end{equation*}
where, as usual, $\kappa = 8\pi G$. Then the canonical pairs $(h_n(\vec{k}),\,\pi_n(\vec{k}))$ label phase space points, with $n=0,\ldots, 6$. These pairs are subject to the scalar/Hamiltonian\, and\, vector/momentum constraints which can be schematically expanded order by order in perturbations,
\begin{eqnarray} \mathbb S(\vec x)&=&\mathbb S^{(0)}+\mathbb S^{(1)}(\vec x)+\mathbb S^{(2)}(\vec x)+ 
\cdots\,  ,\nonumber \\
 \mathbb V_i(\vec x)&=&\mathbb V_i^{(0)}+\mathbb V_i^{(1)}(\vec x)+\mathbb V_i^{(2)}(\vec x) + 
 \cdots\, ,
 \end{eqnarray}
the superscripts denoting the order. The first order constraints $\mathbb V_i^{(1)}(\vec x),\,\,\mathbb S^{(1)}(\vec x)$\, --whose expressions are linear in the dynamical variables $(h_n,\,\pi_n)$--\, constitute a first class system in Dirac's terminology and therefore generate gauge transformations on the linearized fields.  To extract physics, then, one can either gauge fix or pass to the reduced phase space consisting of gauge invariant variables. We will adopt the second approach. Since the configuration space is seven dimensional and we have four first class constraints, there are three true degrees of freedom. The two tensor modes $(h_5, h_6)$ turn out to be gauge invariant by themselves. The third is a scalar mode, obtained by a gauge invariant combination of the  perturbed inflaton, $h_0$, and scalar components, $h_1, h_2$ of the perturbed metric. {We will denote the three true degrees of freedom, encoded in these gauge invariant variables, as follows:
\begin{equation}\hskip-2.2cm
S(\vec k)\, :=  h_0(\vec k)\, +\, \Big[{\f{\sqrt{6}}{\sqrt{\kappa}}}\,\f{\pi_\phi}{a\, \pi_a} \Big]\,\Big(\sqrt{2}h_1 - h_2\Big)(\vec{k});\quad T_1(\vec k)\, := h_5(\vec k)\,, \,\, T_2(\vec k)\, := h_6(\vec k)\,.
\end{equation}
where, as before, $(a,\,\pi_a,\,\pi_\phi)$ refer to the FLRW background.} (Note that there are \emph{no} gauge invariant vector modes to first order.) In what follows we will ignore the remaining four modes that fail to be gauge invariant since they do not play any role in the subsequent analysis. Thus, the total phase space $\Gamma$ of interest will be the product, $\Gamma= \Gamma_0 \times \Gamma_1$, where  $\Gamma_0$ is coordinatized by variables $(a,\pi_{a};\, \phi, \pi_\phi)$ describing the background, and $\Gamma_1$ by $(S, T_1,T_2;\, \pi_{{}_{S}}, \pi_{{}_{T_1}}, \pi_{{}_{T_2}})$, the gauge invariant first order perturbations. In the discussion of dynamics, it is convenient to think of $\Gamma$ as a bundle with (the four dimensional) $\Gamma_0$ as a base space and (the infinite dimensional) $\Gamma_1$ as fibers.

In the cosmology literature, observed Temperature-Temperature (TT) power spectra are plotted using the  \emph{curvature perturbations} $\mathcal{R}$ that are related to $S$ via a rescaling that involves just the background variables: $\mathcal{R} = ({a}/{\sqrt{4\kappa}\,z})\,\, S$\, with\, $z= - (6\pi_\phi)/(\kappa\, \pi_a)$. 
{(Along dynamical trajectories we have: $\pi_\phi = a^2 \phi^\prime $,\, $\pi_a =  - 6\, a^\prime/\kappa$ \,and\, $z= a^2\phi^\prime/a^\prime$,\, where the prime denotes the derivative w.r.t. the conformal time $\eta$.)} Since the proportionality factor is well-behaved during inflation, one can easily pass from one to another. However, in the pre-inflationary era, there is a `turn around' point at which $\pi_\phi$ of the background vanishes whence $\mathcal{R}$ ceases to be well-defined there. Therefore in LQC one uses $\Q = S/ \sqrt{4\kappa}$ as the primary variable for evolution from the bounce to the onset of inflation and then makes the transformation to the curvature perturbation $\mathcal{R}$ for subsequent evolution. Finally, the two tensor modes $T_1, T_2$ representing linearized gravitational waves are often denoted simply by $\mathcal{T}$. 

On this phase space, dynamics is generated by Hamiltonians. Ignoring back reaction, time evolution of the background variables $(a, \phi)$ is generated by the zeroth order scalar/Hamiltonian constraint. Evolution of the first order perturbations $(\mathcal{Q}, \mathcal{T})$ is generated by the second order scalar/Hamiltonian constraint that is quadratic in the first order perturbations (and also depends on the background fields). It provides a lift of each dynamical trajectory on the base space $\Gamma_0$ to the full phase space $\Gamma$. For the scalar perturbation $\Q$, the Hamiltonian is given by
\be \label{eq:ham-sperts}
\mathcal{H}_2^{(\Q)}= \f{N}{2 (2\pi)^3 }\,\, \int d^3 k  \, \left( \f{1}{a^{3}}\, |{\pi}^{(\Q)}_{\vk}|^2 + a\, (k^2+\mathcal{U}) |\Q_{\vk}|^2 \right) \, . \ee
Here ${\pi}^{(\Q)}$ is the momentum conjugate to $\mathcal{Q}$, $N$ is the lapse function that is spatially homogeneous and depends on the choice of the time variable (but not on the first order perturbations), and  $\mathcal{U}$ is determined by the inflaton potential $V(\phi)$ via:
\be \label{eq:potU}
\mathcal{U}(a,\phi, \pi_\phi) = a^2 \left[ V(\phi) \, r-2 V_{\phi}(\phi) \sqrt{r} + V_{\phi\phi}(\phi) \right],
\ee
with $V_{\phi}(\phi)$  and $V_{\phi \phi}(\phi)$, the first and second derivatives of $V(\phi)$ with respect to $\phi$, and $r(\phi, \pi_\phi) = 3 (\kappa\, \pi_\phi^2)/(\pi_\phi^2/2 + a^6\, V(\phi))$\,  {is, modulo a constant, the ratio of the kinetic energy to the total energy density.} Note that the Hamiltonian\, $\mathcal{H}_2^{(\Q)}$\, is \emph{time dependent} because $(a,\, \phi,\, \pi_\phi)$ evolve along the trajectory in the base space $\Gamma_0$. Finally, for the tensor modes, the structure is completely parallel but technically much simpler: The Hamiltonian $\H^{(\T)}$ has the same form as (\ref{eq:ham-sperts}), with $\Q$ replaced by $\T$ \emph{but with} $\U =0$. In what follows, we will focus on the scalar modes; \emph{equations for the tensor modes can be obtained simply by setting $\U=0$}.

{As discussed in section \ref{s2}, the Hamiltonian framework is indispensable in the passage to quantum theory for the FLRW background. On the other hand, the quantum theory of perturbations generally features four-dimensional equations of motion in the Heisenberg picture --as in section \ref{s3}-- without reference to the phase space. Therefore, we will conclude with a summary of the space-time description of the Hamiltonian dynamics of cosmological perturbations summarized above. It will also serves to bring out the covariance of the quantization scheme discussed in the next sub-section. 

Evolution generated by the Hamiltonian (\ref{eq:ham-sperts}) implies that $\Q(\vec{x},\eta)$ satisfies a wave equation on the FLRW background with metric\, $g_{ab}\,\rmd x^a \rmd x^b = a^2(\eta) \big(-\rmd \eta^2 + \rmd \vec{x\,}^2\big)$\, in presence of a time-dependent potential $\U$: 
\be \label{wave-Q} \Big(\Box\, -\, \U(\eta)/a^2 \Big)\,\Q(\vec{x},\eta) =0\, . \ee 
A further technical simplification occurs if one rescales $\Q(\eta,\vec{x})$ to pass to the Mukhanov-Sasaki variable $v(\vec{x},\eta) := a(\eta)\, \Q(\vec{x},\eta)$. The conformal transformation properties of the wave operator implies that $v(\vec{x},\eta)$ satisfies a wave equation in \emph{Minkowski space-time} with metric $\mathring{g}_{ab}\,\rmd x^a \rmd x^b\, =\, -\rmd \eta^2 + \rmd \vec{x\,}^2$\, with `an effective, time-dependent mass': \vskip-0.1cm
\be \label{wave-v}\Big(\mathring\Box\ \,-\,m^2(\eta)\Big)\, v(\vec{x},\eta) =0\, , \ee 
with $ m^2(\eta) = ( -a^2 R/6 +\U) \equiv (-a^{\prime\prime}/a \,+\, \U)(\eta)$, and $R$ and $a$ the scalar curvature and the scale factor of the \emph{physical} FRW metric. Finally, note that, thanks to our rescaling $\Q = S/(\sqrt{4\kappa})$, both $\Q(\eta,\vec{x})$ and $v(\eta,\vec{x})$ have the physical dimensions of a scalar field (since $S$ is dimensionless). Therefore, for evolution equations (\ref{wave-Q}) and (\ref{wave-v}) one can directly use the quantization procedure for scalar fields summarized in section \ref{s3}.} 

\subsection{Quantum theory of perturbations on quantum FLRW geometries}
\label{s4.2}

{In this section we will summarize the passage to quantum theory in LQC. One proceeds in two steps. In the first, following section \ref{s2}, one incorporates quantum gravity effects on the FLRW background by replacing the classical FLRW metric $g_{ab}$ with a quantum state $\Psi_{\rm phy}(a,\phi)$ in the Planck regime around the bounce. In the second step one analyzes the evolution of perturbations on this quantum geometry by exploiting the fact that, so long as the back reaction is negligible, the propagation of perturbations is the same as that on an effective dressed metric $\t{g}_{ab}$,  introduced in section \ref{s3.2}.} 

\subsubsection{The background geometry.}
\label{s4.2.1}

Let us begin with the Hilbert space $\H_0$ of quantum states of the background FLRW geometry. As discussed in section \ref{s2}, it consists of states $\Psi_{\rm phy} (a, \phi)$  satisfying\,\, 
$i\hbar \partial_\phi \Psi_{\rm phy} = \h{H} \Psi_{\rm phy}$ where, however, the operator $\h{H}^2$ now includes the potential $V(\phi)$ in addition to the geometric operator $\Theta$ and therefore depends on the `internal time' $\phi$. As usual, one needs to specify initial conditions to obtain the physically appropriate background $\Psi_{\rm phy}$. For reasons discussed in section \ref{s2}, one focuses on quantum states that are sharply peaked. Then, the first task is to specify initial conditions for \emph{effective trajectories} $(a(\eta), \phi(\eta))$ followed by the peaks, that provide the \emph{quantum corrected} FLRW metric.  

{Therefore let us begin by recalling how initial conditions are chosen for the classical background $(a(\eta), \phi(\eta))$ in the standard inflationary scenario. For concreteness, let us focus on the two most commonly used potentials: the quadratic potential $V(\phi) = \f{1}{2}\,m^2\phi^2$\, and\, the Starobinisky one $V(\phi) = \f{3m^2}{32\pi G}\, \big(1 - e^{- \sqrt{\f{16\pi G}{3} }\,\phi}\big)^2$. Each has one free parameter,\, $m$.\, Initial conditions are specified at the time \,$\eta=\eta_\star$\, when the pivot mode $k=k_\star$ exits the curvature radius, which is well approximated by the radius of the Hubble horizon during the slow roll. Thus, one has to specify $(a, a^\prime,\, \phi, \phi^\prime)$ at $\eta=\eta^\star$. However, rescaling $a(\eta)$ by a constant (leaving $\phi(\eta)$ untouched) corresponds to a gauge transformation so we can set $a(\eta_\star) =1$ while counting the degrees of freedom.  Then, since by definition of $\eta_\star$ the Hubble rate at $\eta_\star$ is determined by the value of $k_\star$, so is $a^\prime(\eta_\star)$. The task of specifying initial conditions reduces to specifying $(\phi, \phi^\prime)$ at $\eta=\eta_\star$. Finally, the initial data has to satisfy the Friedmann equation at $\eta =\eta_\star$ which can be used to fix the value of the mass  parameter $m$ in the potential. Thus, the potential is also fixed.

To specify $(\phi, \phi^\prime)\mid_{\eta = \eta_\star}$, one uses observations.  As explained in section \ref{s5.1}, there are six parameters that characterize FLRW models from an observational perspective. Two of them --the amplitude $A_s(k_\star)$ and the spectral index $n_s(k_\star)$ of scalar modes-- refer to the primordial power spectrum (of curvature perturbations) at the end of inflation. In the slow roll approximation of inflationary scenarios, they are completely determined by the background trajectory, and furthermore, one can invert this relation to obtain the initial data $(\phi, \phi^\prime)\!\!\mid_{\eta_\star}$ of this trajectory from the observed values of  $(A_s(k_\star),\, n_s(k_\star))$. (Of course, since there are error bars on observed values, the initial data --and hence the background FLRW trajectory-- inherit corresponding small uncertainties.) Thus, a judicious mixture of theory and observations implies that initial data for the background FLRW trajectory $(a(\eta),\phi(\eta))$ at time $\eta=\eta_\star$ {(as well as the parameter $m$ in the potential) should lie within a small window.} For details, see, e.g., section 2.2 of \cite{Ashtekar:2016wpi}. Note that while this reasoning shows that FLRW solutions compatible with observations do exist for these potentials, these considerations do not provide an a priori principle to select these trajectories from theoretical considerations.

In LQC, it is natural to specify the initial conditions for solutions of the effective equations at the bounce time $\eta_{{}_{\rm B}}$ (where the modified Friedmann equation \ref{effectiveLQC} implies that the Hubble rate vanishes). Using the same} reasoning as in the classical theory, one can express $m$ as a function of $(\phi, \phi^\prime)\!\!\mid_{\eta_{{}_{\rm B}}}$. {But $m$ is time independent and we already know its value (within error bars) by considerations at $\eta=\eta_\star$. 
Therefore, now the Friedmann equation becomes a constraint on $(\phi, \phi^\prime)\!\!\mid_{\eta_{{}_{\rm B}}}$ which enables us to express $\phi^\prime (\eta_{{}_{\rm B}})$ as a function of $\phi (\eta_{{}_{\rm B}})$. Therefore, $\phi (\eta_{{}_{\rm B}})$ alone suffices to determine an effective trajectory. (Furthermore, since $\rho(\eta_{{}_{\rm B}}) = \rho_{\rm max}$ is finite and both potentials are positive, $\phi(\eta_{{}_{\rm B}})$ has to lie in a finite interval.) In the early LQC literature on relation to CMB observations, the freedom in the choice of initial conditions for the FLRW background was generally encoded in the parameter $\phi_{\rm B} \equiv \phi (\eta_{{}_{\rm B}})$. 

Since these constraints on intial data at the bounce arise from general properties of effective dynamics, it follows that every effective trajectory satisfies them (for the chosen value of $m$). Now, for compatibility with observations, we are interested only in the effective trajectories whose initial data  $(\phi, \phi^\prime)$ at $\eta=\eta_\star$ lies in the tiny window selected by $(A_s(k_\star),\, n_s(k_\star))$. Therefore, one might expect their initial data $\phi_{\rm B}$ at the bounce time $\eta_{{}_{\rm B}}$ would also lie in a tiny interval, essentially fixing the initial data at $\eta_{{}_{\rm B}}$. Surprisingly, this is \emph{not} the case. For `most' values of $\phi_{\rm B}$ in the permissible interval, the effective trajectories satisfy the observational constraints at $\eta_\star$!}  What varies from one trajectory to another is the number $N_{\rm pre}$ of e-folds between the bounce time $\eta= \eta_{{}_{\rm B}}$ and the `onset' of inflation $\eta=\eta_\star$. For definiteness, let us suppose that $\phi_{{}_{\rm B}}$ is positive and $\phi^\prime_{{}_{\rm B}}$ is negative so the inflaton is rolling down the potential at the bounce. Then, larger the value of $\phi_{{}_{\rm B}}$, the higher the value of $N_{\rm pre}$. Currently, $N_{\rm pre}$ is used to encode the freedom in the choice of initial conditions at the bounce for the FLRW background. 

For each choice of $N_{\rm pre}$ one can consider cosmological perturbations and work out the power spectra observed by CMB missions. The early work \cite{aan3} showed that there is a small pencil of permissible effective trajectories with a desirable dual feature: all power spectra (i) agree with predictions of standard inflation for $\ell \gtrsim 30$; \emph{and} (ii) are modified for smaller values of $k$ for which there are anomalies (even after taking the larger error bars into consideration). For these trajectories $N_{\rm pre} \approx 16$ (allowing for variations of a couple of e-folds), and the kinetic energy of the inflaton dominates over its potential at the bounce. Now, 
in their 2015 \cite{2016} as well as 2018 \cite{2020} data releases, the PLANCK team suggested that the origin of these anomalies may be rooted in fundamental physics. Consequently, the LQC community has focused on FLRW effective backgrouds with $N_{\rm pre} \approx 16$.  Conceptually, this strategy for selecting the background geometry is the same as in the standard inflationary scenarios where the background FLRW solution is also picked out using input from observations. 

Nonetheless, one can ask whether there are general principles that naturally pick out the value $N_{\rm pre} =16$. Such a principle was proposed already in 2016, using an interplay between the full quantum gravity effects at the bounce due to the area gap of LQG, and late time physics at the surface of last scattering \cite{Ashtekar:2016wpi}. While the use of the area gap at the bounce is natural, the use of the surface of last scattering to represent late time is less compelling. Therefore, the principle is regarded as a first step, or a pointer to a better and deeper approach --it is analogous to the Bohr atom that paved the way to more fundamental treatments of the hydrogen atom due to Pauli and Schr\"odinger. For initial conditions selected by this principle, kinetic energy dominates at the bounce;  it is greater than the potential energy by a factor $10^{9}$ for the quadratic potential and $10^{11}$ for the Starobinsky. 

Interestingly, in this `pre-inflationary epoch' the FLRW background is in the deep Planck regime for less than just two e-folds, after which the curvature drops below {$10^{-4}$} in Planck units. Nonetheless, in the short quantum gravity epoch one needs to replace the effective trajectories by sharply peaked quantum states $\Psi_{\rm phy}$ and evolve cosmological perturbations on these quantum geometries. Since the kinetic energy continues to overwhelm the potential energy in this phase, the effect of $V(\phi)$ on the evolution is completely negligible. This is an important technical simplification: $\phi$ can be treated as a \emph{free} scalar field and, as in section \ref{s2.2}, we can use\, $i\hbar\,\partial_\phi \Psi_{\rm phy} = \sqrt{\Theta}\, \Psi_{\rm phy}$\, to evolve the quantum state! At the end of this phase, quantum fluctuations of $\Psi_{\rm phy}$ are negligible and the background FLRW geometry is extremely well described by the effective trajectory that includes leading order quantum corrections. Finally, well before the time $\eta= \eta_\star$, signaling the `onset' of inflation, the leading order quantum corrections encoded in the effective trajectories also become completely negligible because the curvature falls below $10^{-11}$ times the Planck curvature and one can use the classical FLRW geometry as in standard inflation.

This concludes our discussion of the background geometry. Technically, a key simplification occurs because the potential can be neglected during the epoch in which one needs to use the full quantum state $\Psi_{\rm phy}$. While this deep quantum gravity phase is short, as already mentioned, it is sufficient to alter the primordial power spectrum --and hence also various observed power spectra-- for $\ell \lesssim 30$, leaving no observable trace on the $\ell >30$ modes. This issue will be discussed in detail in sections \ref{s5.2} and \ref{s5.3}.}

\subsubsection{Cosmological perturbations}
\label{s4.2.2}

We can now turn to the evolution of cosmological perturbations. In full LQG, quantum geometry is described by spin-networks \cite{al-lqg,Rovelli2004LQG,thiemann-lqg}. Scalar fields `live' on the nodes of these networks and gravitons, on the links. This description is regarded as more fundamental and the familiar Fock representations in classical space-times as approximations that are adequate when the curvature is much smaller than the Planck scale (see, e.g.,\cite{Ashtekar_2001,Ashtekar_2002, Varadarajan_2002}). On the other hand, in LQC quantum FLRW geometry is more conveniently described by wave functions $\Psi_{\rm phy}(a,\phi)$ and, as discussed in section \ref{s3.2}, even in the Planck regime the evolution of scalar and tensor modes on the quantum  background $\Psi_{\rm phy}$ is equivalent to their evolution on a quantum corrected FLRW background given by the dressed metric $\t{g}_{ab}$ determined by $\Psi_{\rm phy}$, so long as the back-reaction is negligible. Thus, one can use Fock representations for cosmological perturbations albeit on \emph{quantum corrected} $\t{g}_{ab}$.
\footnote{The total Hilbert space $\H_{\rm tot} = \H_{\rm LQC} \otimes \H_{\rm pert}$ mirrors the `hybrid' structure of Gowdy models discussed in section \ref{s2.3}, which also motivated the path taken for cosmological perturbations. }

This tremendous simplification vis a vis full LQG can be traced back to the symmetry reduction. Interestingly, it has an analogy in atomic physics. While QED provides the fundamental description of the electromagnetic interaction, for laboratory investigations of properties of the hydrogen atom it generally suffices to just solve the Dirac equation in a central potential. This spherically symmetric reduction of {QED is drastic; in particular it removes all photons! Nevertheless, it turns} out to be adequate for almost all laboratory experiments. {For these, a fundamental description of the atom in the framework of full QED would be overkill}. The early universe can be regarded as the `hydrogen atom' of quantum gravity.

The LQC investigations of cosmological perturbations have been carried out both {\smash{for $\Q(\vec{x},\eta)$ of Eq. (\ref{wave-Q}) and the rescaled Mukhanov-Sasaki variable $v(\vec{x},\eta)$ of Eq. (\ref{wave-v}).}}\\  In both cases, in the Planck regime immediately following the bounce, the fields propagate on dressed backgrounds of Eqs.\! (\ref{atilde})-(\ref{Utilde}). As noted above, immediately after this short phase, the dressed backgrounds become indistinguishable from the effective backgrounds and the effective background also becomes indistinguishable from the classical one well before the pivot mode $k_\star$ exits the Hubble horizon.

For $\Q(\vx,\t\eta)$, one can follow the procedure outlined in section \ref{s3.2} directly. Thus, the field operator $\h{\Q}(\t\eta,\vec{x})$ can be expanded in terms of creation and annihilation operators for any `positive frequency' basis $q_{k}(\t\eta)$ as 
\be \label{qo}
\h\Q(\vx,\t\eta) = \frac{1}{(2\pi)^3}\, \int \rmd^3 k\,\, [q_{k}(\t\eta) \h{A}(\vk)\, + \, q^{\star}_{k}(\t\eta) \h{A}^{\dag}(-\vk) ]\,\, e^{i\vk\cdot\vx} \, \ee
subject to the evolution equation, that descends from (\ref{wave-Q}),
\be \label{q1}
q^{\prime\prime}_{k} + (2\t{a}^{\prime}/\t{a})(\t\eta)\,\, q^{\prime}_{k} (\t\eta) + (k^{2} + \U(\t\eta)) \, q_{k}(\t\eta) =0\, ,\ee
where the prime now denotes the derivative with respect to $\t\eta$, and the normalization condition 
\be \label{q2}
 \t{a}^{2}(\t\eta)\,\, \big(q_{k}\,q^{\star\prime}_{k} - q^{\prime}_{k}\, q^{\star}_{k}\big)(\t\eta) = i\, . \ee
As usual, the annihilation and creation operators $\h{A}({\vk})$ and $\h{A}^{\dag}({\vk})$ satisfy the standard commutation relations
\be [\h{A}({\vk_{1}}),\, \h{A}^{\dag}({\vk_{2}})]\, = \, \hbar\, (2\pi)^3\,\delta (\vk_{1},\vk_{2})\, . \ee
As in section \ref{s3.1}, one defines $|0\rangle_{\{q_k\}}$ as the Heisenberg state annihilated by all $\h{A}_{\vk}$ and generates the Fock space of quantum states by repeatedly operating on it by creation operators. Since both the vacuum state and the Fock space depend on the choice of the basis 
$\{q_k(\t\eta)\}$, one needs initial conditions to restrict this freedom. 

Let us now consider the Mukhanov-Sasaki field $\h{v}(\vx,\t\eta)$. It can be expanded in terms of creation and annihilation operators as in (\ref{qo}) with $q_{k}(\t\eta)$ replaced by $v_{k}(\t\eta)$ satisfying  the dynamical equation
\be \label{v1}
v^{\prime\prime}_{k}(\t\eta) \,+\, (k^{2} + m^{2}(\t\eta)) \, v_{k}(\t\eta) =0\,\ee
that now descends from (\ref{wave-v}), and the normalization condition
\be \label{v2} \big( v_{k}\,v^{\star\prime}_{k} - v^{\prime}_{k}\, v^{\star}_{k}\big)(\t\eta) = i\, . \ee
Thus, the situation is analogous to that for $\h\Q(\vx,\t\eta)$, but with a key difference in the way the Planck scale curvature near the bounce features in the evolution equation. Since $\h{v}(\vx,\t\eta)$ propagates on a fixed \emph{Minkowski} background $\mathring{g}_{ab}$, the wave operator\, $\mathring{\Box}$\, of Eq. (\ref{wave-v}) is Minkowskian \emph{also in the Planck regime} near the bounce. Dynamics of $\h{v}(\vx,\t\eta)$ senses the physical (Planck scale) curvature near the bounce only through the `time-dependent mass' term, $m^2(\t\eta) = ( -\t{a}^2 \t{R}/6\, +\,\U)(\t{\eta}) \equiv (-\t{a}^{\prime\prime}/\t{a} \,+\, \U)(\t\eta)$. Since for the kinetic energy dominated bounces under consideration\, $\U$\, is negligible in the Planck regime, quantum gravity corrections to the dynamics of $\hat{v}(\vx,\t\eta)$ are governed just by the curvature term $\t{a}^2 \t{R}/6\, \equiv \t{a}^{\prime\prime}/\t{a}$ of the physical dressed metric. 
\footnote{As discussed in \ref{a1}, because of quantization ambiguities, an additional term of geometric origin can also appear in the evolution equation of $\hat{v}(\vx,\t\eta)$.}

Again, the vacuum state and the Fock space depend on the choice of the basis $\{v_k(\t\eta)\}$. In standard inflationary scenarios one requires that the state be the de Sitter invariant vacuum at time $\eta\!=\!\eta_\star$ when the pivot mode $k_\star$ exits the Hubble horizon. But near the bounce the background geometry is \emph{very} different from that of de Sitter space-time. While the Hubble  rate is a constant in de Sitter, it is \emph{highly} dynamical near the bounce: It vanishes at the bounce and reaches its maximum, Planck scale value in a fraction of an e-fold! Nonetheless, even in this phase, dynamics is invariant under the Euclidean group consisting of space-translation and rotational symmetry shared by both the metric and the `time-dependent mass' term. Can we mimic the procedure used in standard inflation, replacing the de Sitter group with the Euclidean group? This is not possible because vacuum state $|0\rangle_{\{v_k(\t\eta)\}}$ is invariant under this group for \emph{every} choice of the basis! One needs additional information  --e.g., the initial conditions on $v_k (\eta)$ at (or in the vicinity of) the bounce-- to eliminate this freedom and arrive at a unique vacuum.  {Additional input is unavoidable if initial conditions are not specified `in the middle of the evolution' --e.g., $\t\eta\!=\!\t\eta_\star$-- where space-time geometry happens to have more symmetries than those imposed by homogeneity and isotropy.} {The existence of a  pre-inflationary phase in which space-time geometry is \emph{very} different from de Sitter makes it unnatural to use the symmetries available only during inflation to select the vacuum.}  

Now, since the dynamical equation (\ref{v1}) is a second order ODE, the basis is normalized, and multiplying $v_k(\t\eta)$ by a (time-independent) phase factor does not change the representation,  freedom in the choice of the initial data at $\t\eta\! =\! \t\eta_{{}_{\rm B}}$ can be encoded in two $k$-dependent \emph{real} parameters, $D_k\in \mathbb{R}^{+}$ and $C_k\in \mathbb{R}$:
\begin{equation}\label{eq:ID-v}
   v_k (\t{\eta}_{{}_{\rm B}})\,=\, \frac{1}{\sqrt{2 D_{k}}}\,,\qquad {\rm and} \qquad
   v^\prime_{k} (\t{\eta}_{{}_{\rm B}})\,=\,{\frac{\sqrt{D}_{k}}{\sqrt{2}}}\,(C_k-i)\, .  
\end{equation}
Therefore, to select a preferred basis --that then determines a vacuum $|0\rangle$ and the associated Fock representation-- one needs to provide a procedure to fix this 2-parameter freedom. We will conclude with a summary of the main strategies that have been used in the LQC literature. 

\emph{(i) Preferred instantaneous vacuum:} As discussed in section \ref{s3.1}, it is natural to restrict oneself to basis $v_k$ that are adiabatic to order 4 so that one can compute the expected stress-energy tensor in this Heisenberg state and check that the contribution to the energy density and pressure of first order cosmological perturbations is negligible compared to that in the quantum corrected background metric $\t{g}_{ab}$. This requirement is a restriction on the choice of $D_{k}$ and $C_{k}$. But since the adiabatic regularity restricts only the ultraviolet behavior of the basis function, even with 4th order regularity, we are left with an infinite dimensional freedom. Fortunately, for FLRW metrics there is a natural prescription to eliminate it: There is a unique instantaneous vacuum $|0\rangle_{\t\eta}$ at any given time $\t\eta$ for which the renormalized stress energy tensor of $\hat{v}$ vanishes at time $\t\eta$, mode by mode. In the literature, it is referred to as the ANA-vacuum \cite{ANA}. This prescription can be applied already in Minkowski space and there it selects the standard Fock vacuum. In addition, $|0\rangle_{\t\eta}$ has good ultraviolet behavior in all FLRW space-times since it is `4th order regular' (by construction), and this property is preserved under time evolution. These properties are not shared by the older strategies to select a vacuum, such as `instantaneous diagonalization of the Hamiltonian'.  However, this method to eliminate the freedom in the choice of $D_k$ and $C_k$ requires a preferred instant of time. Now, in the classical theory the only invariantly defined preferred instant corresponds to the big bang singularity. In LQC, on the other hand, it is the bounce time ${\eta_{{}_{\rm B}}}$ and all fields are regular there. Starting with \cite{aan2,aan3}, $|0\rangle_{\eta_{{}_{\rm B}}}$ has been used in several LQC investigations to analyze the evolution of cosmological perturbations. 

\emph{(ii) Vacuum that minimizes uncertainties:}  Sometime ago Penrose proposed a physical principle to narrow down initial conditions for the universe in classical general relativity \cite{Penrose2004}: As one approaches the big bang, the Weyl curvature must vanish; the curvature singularity is entirely in the Ricci part. The intent behind this restriction is to forces the space-time geometry to be homogeneous and isotropic as the big bang is approached. In LQC, the big bang is replaced by the big bounce and the classical metric is replaced by the quantum state $\Psi_{\rm phy}$. Because of the symmetry reduction to the homogeneous-isotropic sector, all these states are automatically annihilated by the Weyl tensor operator. However, when one includes perturbations, the situation becomes more interesting. For simplicity let us focus on tensor modes. (Scalar modes are discussed in \cite{Ashtekar:2016wpi}.) Now, the commutator of the electric and magnetic parts of the Weyl tensor is a multiple of identity whence  there is \emph{no state} $\Psi_{\rm phy} \otimes \psi$ that is annihilated by the Weyl tensor operator. However, for perturbations on stationary background space-times one can select a unique state $\psi_0$ of a field such that the expectation values of both the electric and magnetic parts vanish, the quantum uncertainties are equal and assume minimal possible values allowed by the commutation relation. This procedure can be systematically generalized to the Planck regime around the bounce, outside which the curvature is \emph{less than} $10^{-4}$ in Planck units. However, since the background $\t{g}_{ab}$ is highly dynamical, now one obtains a small ball of permissible states $\psi$ --rather than a unique one-- that maximize `quantum homogeneity and isotropy' in a precise sense. But since the ball is compact, one can seek a state in it that minimizes another uncertainty: that in the operator representing the metric perturbation \emph{at the end of inflation}. This state would be sharply peaked about a perturbed classical metric, signaling the emergence of classicality thereafter. It turns out that the required state $|0\rangle$ exists and is unique. In the LQC literature $|0\rangle$ is referred to as the Ashtekar-Gupt vacuum \cite{AshtekarGupt2017}. 

{\emph{(iii) Asymptotic Hamiltonian Diagonalization (AHD):} This state is obtained by requiring a Hamiltonian operator for the perturbations that is diagonal {\emph{at all times}} in the ultraviolet regime. {This is achieved by performing} redefinitions of perturbations via canonical transformations that depend on the cosmological background degrees of freedom. The construction recovers the standard vacuum in Minkowski space and the Bunch-Davies vacuum in de Sitter.
Moreover, the resulting asymptotic expansion {in the expression of the basis functions} $v_k$ allows for a natural continuation to all wavelengths in cosmological scenarios of physical interest, such as: Fast/slow-roll inflation, and pre-inflationary LQC phases \cite{non-osc3,MMVBYCscalar,MMVBYCtensor,non-osc6}. Interestingly, it has been shown to be a Hadamard state \cite{non-osc-sles1}, {and to lie in the small ball of states that maximize `quantum homogeneity and isotropy' in the sense of {\emph{(ii)}} \cite{non-osc2,non-osc4}.} 
In fact, the primordial power spectrum resulting from it has features very similar to those of the Ashtekar-Gupt vacuum, displaying near-scale-invariance for mid-to-short wavelengths and a sharp suppression for large wavelengths. The fact that this primordial power spectrum has a non-oscillatory dependence on the wavelength has motivated referring to this state as NO-AHD in the LQC literature. This strategy was originally proposed in \cite{ENTMM-AHD}, and further developed in \cite{non-osc3,non-osc4,non-osc2}.

\emph{(iv) States of low energy (SLEs):} These states were first introduced for scalar fields in cosmological spacetimes by Olbermann \cite{Olbermann:2007gn}. They minimize the smeared energy density measured by a geodesic observer along a timelike curve, using a test function with compact support in proper time. They turn out to be Hadamard states \cite{Banerjee:2020kll}. In LQC, SLEs have been considered for cosmological perturbations in  \cite{non-osc-sles1,non-osc-sles2}, where the {support of the} test function naturally incorporates the bounce regime with Planck scale curvature. These states are qualitatively similar to 2nd-order adiabatic states, unless the test function has support on the post-bounce branch. In this case, they produce an infrared-suppressed power spectrum compatible with that resulting from the first vacuum state with non-oscillatory properties that was proposed in the context of LQC \cite{hyb-inf6,hyb-inf7,non-osc1}. This state was originally defined by minimizing, mode by mode, fast and time-dependent oscillations in the power spectrum over a chosen interval around the pre-inflationary phase, including the quantum bounce \cite{hyb-inf6}. {This minimization scheme recovers the well-known vacua in Minkowski and de Sitter spacetimes.} {This state { produces a power spectrum at the end of inflation qualitatively similar to the one} obtained by allowing for a fast-roll phase before the slow-roll of inflation, without any reference to the bounce {(see e.g. \cite{LindeIR})}. Therefore, with this choice,  departures from standard inflation occur at a $k$-scale smaller by 2-3 orders of magnitude compared to choices \emph{(i)-(iii)}\cite{non-osc3}.} 

In contrast to the preferred instantaneous vacuum {that refers only to the Planck regime, procedures \emph{(ii) - (iv)} are non-local in time since they also refer to the subsequent evolution. They depend on an interplay between the Planck regime near the bounce and dynamics during the standard slow roll phase where the curvature is \emph{much} lower. Thus, there is physical input in addition to the restrictions at or near the bounce. The main strength of the availability of a variety of proposals is that {they can be used to check the robustness of the final results.}} 

\subsection{Discussion} 
\label{s4.3}

In the last two subsections we have presented the evolution equations of quantum fields $\h\Q(\vx, \eta)$  and $\h{v}(\vx, \eta)$ representing cosmological perturbations in LQC starting from the bounce to the end of the slow roll phase of inflation. Given any of the vacuum states $|0\rangle$ discussed above one can calculate the two-point correlation function of the Heisenberg operators. Comparison with findings of the CMB missions is more direct if one works in the momentum space since the power spectrum for observables is then expressible directly in terms of the correlation functions. For example, for the Mukhanov-Sasaki field the power spectrum $\mathcal{P}_{\!v}(\tilde \eta,\vec k)$ for a mode $\vk$ at time $\t\eta$ {a few e-folds after the mode $\vk$ exists the Hubble horizon during the slow roll phase of inflation} is given by
\be  
\label{eq:2pcf} {
\langle 0|\,\{\hat{v} (\tilde\eta,\,\vec k) \hat{v} (\tilde \eta,\, \vec{k}^\prime)\}\,|0\rangle= (2\pi)^3\ \delta(\vec k{+}\vec{k}^\prime)\,\, \frac{2\pi^2}{k^3}\, \mathcal{P}_{\!v}(\tilde \eta,\vec k) \, \, , }
\ee
where operators on the left hand side are symmetrized and
\be
\h{v}(\vk,\t\eta) =   v_{k}(\t\eta) \h{A}(\vk)\, + \, v^{\star}_{k}(\t\eta) \h{A}^{\dag}(-\vk) \,.
\ee 
An expansion of $\h{v} (\vx,\t\eta) $ in terms of creation and annihilation operators yields an expression of  $\mathcal{P}_{\!v}(\tilde \eta,\vec k)$ in terms of the basis vectors $v_k(\t\eta)$ that define the vacuum state $|0\rangle$:
\be \label{eq:PS} 
\mathcal{P}(\tilde \eta,\vec k)=
\hbar \frac{k^3}{2\pi^2} \, |\,v_k(\tilde{\eta})\,|^2. 
\ee
$\mathcal{P}(\tilde \eta,\vec k)$ evaluated at the end of slow roll inflation is referred to as the `primordial power spectrum'. As noted in section \ref{s4.1}, expressions for tensor modes can be obtained simply by setting $\U(\t\eta) =0$. In FLRW space-times the scalar and tensor modes remain decoupled under dynamics. As discussed in \ref{a2}, this is not the case in non-isotropic models. 

\vskip0.1cm
We will conclude with a few remarks.\vskip0.1cm

1. The dynamical equation (\ref{v1}) for $v_k$ (and (\ref{q1}) for $q_k$) do not have closed form solutions. In most of the work on observational consequences of LQC, they are solved using high precision numerics (e.g., to ten digit accuracy in \cite{Ashtekar:2016wpi}). However, some analytical approximations have also been found using two strategies: (i) studying the asymptotic limits ($k^2 \ll |\tilde a''/\tilde a-{\cal U}|$), see \cite{SVicente:2022ebm}, and ($k^2 \gg |\tilde a''/\tilde a-{\cal U}|$) using for instance the adiabatic approximation, and, (ii) for some potentials, by approximating the time-dependent function $\tilde a''/\tilde a-{\cal U}$ by potentials for which solutions are known \cite{non-osc3,non-osc6,Zhu:2016dkn,Pan:2023aiv,MenaMarugan:2024zcv} {(see \cite{ENMMYCpotential} for a semi-analytical study including $\mathcal{U}$). }
 
{2. It is clear from Eq. (\ref{eq:PS}) that LQC predictions differ from those of standard inflation for modes $k$ for which the LQC\, $v_k (\t\eta)$\, differ from the Bunch-Davies modes\, $\mathring{v}_k (\t\eta)$\, at $\t\eta\!=\!\t\eta_\star$. For $\t\eta\!>\!\t\eta_\star$, the dressed and effective metrics are indistinguishable from the classical FLRW metric $g_{ab}$, whence both sets of modes satisfy the same evolution equation. It then follows that they are related by \emph{time independent} Bogoliubov coefficients $\alpha_k, \, \beta_k$, satisfying $|\alpha_k|^2 - |\beta_k|^2 =1$, via:
\be v_k(\t\eta) = \alpha_k\, \mathring{v}_k (\t\eta)\,+\, \beta_k\, \mathring{v}^\star_k (\t\eta)\ee
\emph{for all} $\t\eta \ge \t\eta_\star$. Therefore, for any time $\t\eta > \t\eta_\star$, the LQC power spectrum $\mathcal{P}(\tilde \eta,\vec k)$ computed using the vacuum $|0\rangle_{\{v_k\}}$ would be related to  $\mathring\mathcal{P}(\tilde \eta,\vec k)$ of standard inflation via:
\be \mathcal{P}(\tilde \eta,\vec k)\,=\, |\alpha_k\,+\,\beta_k|^2\,\,\mathring\mathcal{P}(\tilde \eta,\vec k), \ee
if $\mathring{v}_k$ is chosen to be real at time $\t\eta$. Quantum geometry effects dominate only in the deep Planck regime very close to the bounce. But their imprints persist under evolution. As we discuss in section \ref{s5.2}, the net effect is that $|\alpha_k\,+\,\beta_k|^2 \not\approx 1$ only for small wave numbers where, interestingly, the scale is set by the universal value of the curvature at the bounce. As a result, the LQC primordial spectrum differs from that of standard inflation only at large angular scales. Furthermore, the factor $|\alpha_k\,+\,\beta_k|^2$ is essentially the same for scalar and tensor modes whence the tensor to scalar ratio in LQC is the same as that in standard inflation.}

 3. {The Planck regime of full LQG is rich with many important features that are also subtle. However, our CMB observations are not sensitive to most of them. In the transition from LQG one can safely apply two filters to retain just the relevant features. First, as we saw in section \ref{s2}, in the spatially homogeneous and isotropic sector, one can filter out most of the intricacies associated with spin networks and replace quantum states by wave functions $\Psi_{\rm phy}(a,\phi)$ and still retain key features of quantum geometry responsible for the singularity resolution. Second, as we summarized in \ref{s3.2}, cosmological perturbations are not sensitive to all the quantum fluctuations encoded even in the simplified $\Psi_{\rm phy}(a,\phi)$. Therefore, one can filter out most of them and just retain 
the} quantum geometry effects encoded in the $\hbar$-dependent terms of the dressed metric $\t{g}_{ab}$. It is this simplification that enables concrete calculations of imprints of the Planck scale physics on observed power spectra mentioned above. However, as emphasized above, this simplification holds only if the back reaction of cosmological perturbations is negligible.  Although there are proposals in the literature to justify this test field approximation systematically \cite{hyb-inf4,hyb-inf5}, the current detailed investigations rely 
on explicitly checking the validity of this approximation by computing the stress-energy tensor of perturbations and comparing it with that of the dressed background $\t{g}_{ab}$.  

4. In general, factor order ambiguities arise in the passage to quantum theory, especially for theories with non-linear constraints. Even for sharply peaked quantum states used to describe the background geometry, as discussed in section \ref{s2.4} (in connection with mLQC) these ambiguities can become important for the pre-bounce dynamics. Similarly, for perturbations, there can be modifications in the dispersion relation associated with Eq. (\ref{q1}) for very large $k$ \cite{Han:2020iwk}. Finally, as discussed in \ref{a1}, the factor ordering ambiguities associated with the quantum background geometry entering the Hamiltonian for the perturbations can lead to interesting differences in the time dependent mass term that enters the evolution equation (\ref{v1}) of the Mukhanov-Sasaki modes $v_k(\t\eta)$ \cite{ENMdBMMmass}. These issues are of conceptual and mathematical interest but have not led to any notable differences in observable predictions \cite{MMVBYCscalar,MMVBYCtensor}.
\section{Observational Implications}
\label{s5} 

In this section we discuss the two-way bridge between LQC and observations. We begin by recalling how predictions of cosmological models are tested using CMB observations and then summarize why, contrary to one's first expectations, the pre-inflationary dynamics \emph{can} leave observational imprints on the CMB power spectra. In the third part, we review the passage from the fundamentals of LQC to the CMB observations. We conclude in the fourth part with a discussion of how the CMB observations, in turn, can inform fundamental theory: They provide a completely independent check on the value of the area gap $\mathring\Delta$ of LQG!

\subsection{The \lcdm models}
\label{s5.1}

\lcdm universes are characterized by six parameters \cite{Planck2018Parameters}. The first two --the amplitude $A_s$ and the spectral index $n_s$ for the scalar modes $\mathcal{R}$ of cosmological perturbations-- are used in a standard ansatz (\SA) for the primordial power spectrum, motivated in part by the near scale invariance predicted by inflationary scenarios:
\be \label{SA} 
\mathcal{P}_{\mathcal{R}}(k)\, =\, A_{s}\, 
\left(\f{k}{k_{\star}}\right)^{n_{s}-1}\!\!\!.\ee 
Here $k$ is the wave number in the Fourier decomposition of the power spectrum on the celestial sphere and $k_\star$, the pivot scale set by the CMB missions. Had space-time geometry been accurately modeled by an exact de Sitter metric during inflation, {\smash{we would have $n_s=1$, and the} power spectrum would be scale invariant. However, observations show that there is a slight excess of power at small $k$ --i.e., the power spectrum has a \emph{red tilt}-- and {\smash{hence $n_s$ is slightly less than $1$.} 

The next two parameters are the baryonic and cold matter densities $\Omega_b h^2$ and $\Omega_c h^2$. They play an important role in the propagation of cosmological perturbations starting from the end of inflation. The last two parameters  --the angular scale $100\, \theta_{MC}$ of acoustic oscillations, and the optical/reionization depth, $\tau$-- govern the propagation of perturbations starting from the last scattering surface. Given values of these four parameters, known astrophysics can be used to predict observable features of the CMB, starting from the primordial spectrum of Eq.(\ref{SA}).

More precisely, for each choice of the six parameters, one can calculate four corre\-lation functions $C^{\TT}(\theta),\, C^{\TE}(\theta),\, C^{EE}(\theta),\, C^{\phi,\phi}(\theta)$, where the superscripts $T\,E,\,\phi$ stand for temperature, electric polarization and lensing amplitude, respectively, and $\theta$ is the separation angle between any two points on the celestial sphere. For the full range of observable modes, statistical errors are more accurately reflected in their spherical harmonic decompositions $C^{XX}_{\ell}$ that are (almost) uncorrelated for distinct $\ell$ and can therefore be treated as independent observables, a property not shared by the four $C^{XX}(\theta)$. The Planck collaboration has measured these functions \cite{planck5}. The statistical analysis of the data, using the Markov-Chain Monte Carlo method, provides the posterior probability distributions for the six parameters. In particular, the maximum likelihood values of the marginalized probability distributions determine a \lcdm universe. Observations of the PLANCK collaboration \cite{planck6} provide these values (together with the corresponding 1-sigma spreads); this is the `\lcdm universe according to PLANCK' (within the 68\% confidence level, characterized by $1\,\sigma$ contours). 

\begin{figure}
\includegraphics[width=3.0in,height=1.6in]{ClTT_SA.JPG}
\hskip1cm  
\includegraphics[width=2.7in,height=1.6in]{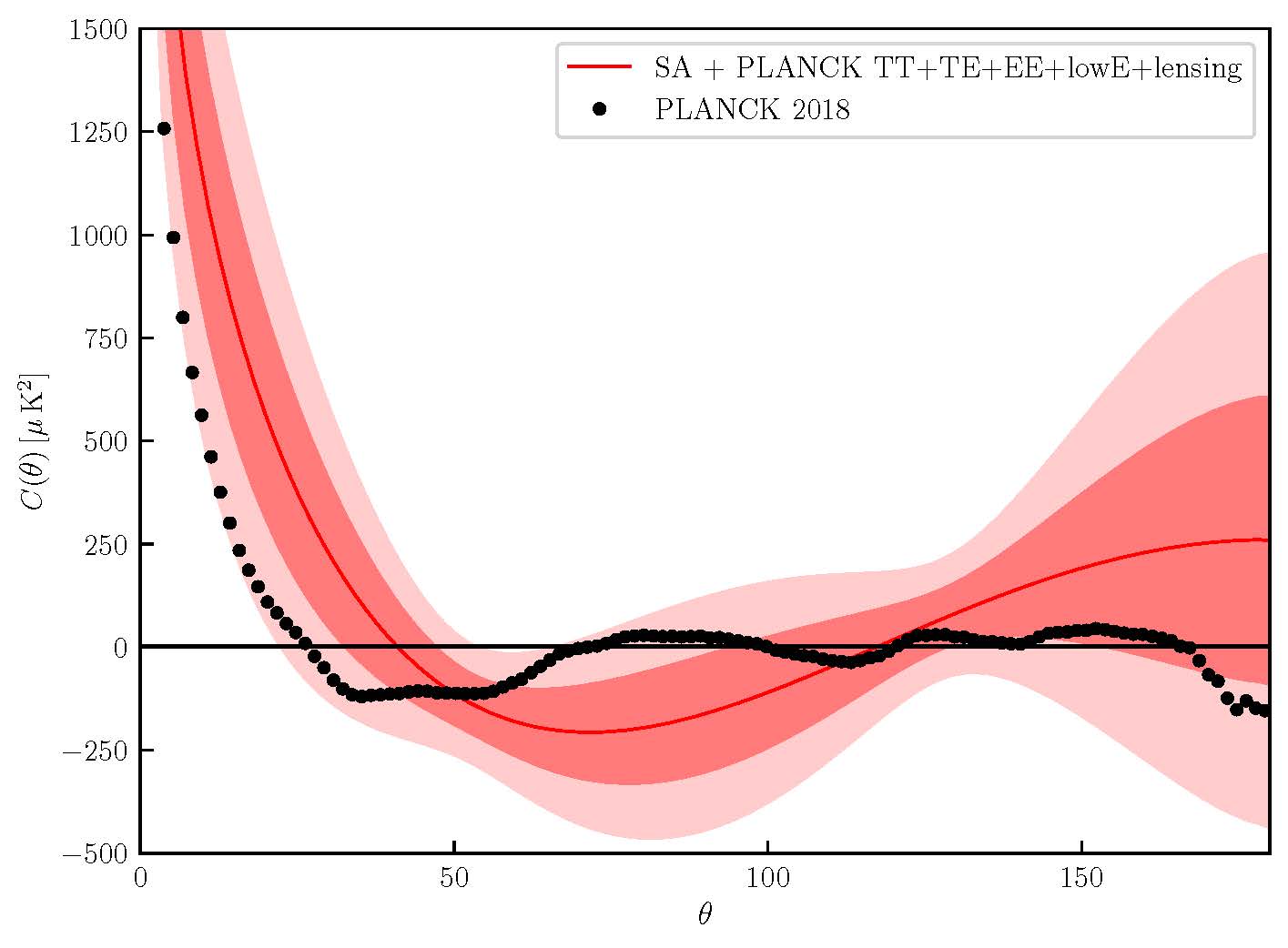} 
\caption{\footnotesize{{\emph{Left Panel: The {(TT+TE+EE+lowE+lensing)} {\rm{PLANCK}} power spectrum}} \cite{planck5}.} The (red) continuous curve is the theoretical prediction from the standard ansatz of Eq. (\ref{SA}) while the (black) dots with error bars refer to observations. As usual, the horizontal axis uses a logarithmic scale for $\ell \lesssim 50$ but a linear scale for $\ell \gtrsim 50$.\\ 
{\emph{Right Panel: Large scale power anomaly as measured by $C(\theta)$.}} The (red) continuous curve is the theoretical prediction from \SA with 68\% and 95\% confidence level contours arising from cosmic variance, while the (black) dots represent the 2018 PLANCK team measurements.  (Credits \cite{ags}. This plot is discussed in section \ref{s5.3}.) }
\label{AAFig1}
\end{figure}

As the left panel of Fig.~\ref{AAFig1} shows, the TT power spectrum is in excellent agreement with the theoretical predictions using \SA at small angular scales ($\ell >50$). This is especially noteworthy because the instrumental errors are minuscule in this range. However, for $\ell \lesssim 30$ one finds power suppression relative to the theoretical prediction. (The right panel is discussed in section \ref{s5.3}.) This \emph{power suppression anomaly} points to a tension between standard inflation --i.e., the use of the ansatz (\ref{SA}) for all $k$-- and observations. As we discuss in section \ref{s5.3}, the four power spectra have other anomalous features as well. These arise from further checks: once a six-parameter \lcdm model is selected, one can subject it to consistency tests. For example, the lensing amplitude $A_L$ is set to unity in this construction. One can let this parameter vary and test if this value is consistent with observations. A more important check will be provided by the value of the optical/reionization depth $\tau$ which has varied noticeably from COBE to WMAP to PLANCK missions. In the 2018 Planck data, the relative error for $\tau$ is $\sim\!\! 13\% $ while that for the other 5 parameters is less than $\lesssim 0.6\%$. \,$\tau$ will be measured by independent missions which are expected to significantly constrain its value, providing us with independent checks on the current \lcdm model \cite{Fialkov_2016}. 

\subsection{The pre-inflationary dynamics: An {\rm{UV-IR}} interplay} 
\label{s5.2}

During inflation, space-time curvature is $\sim\!\!10^{-12}$ in Planck units whence (as LQC confirms) one can ignore the effects of full quantum gravity during inflation and of course subsequently. But near the big bang of classical GR and near the bounce time $\t\eta=\t\eta_{{}_{\rm B}}$, curvature reaches the Planck scale. Nonetheless it was often argued that the quantum gravity effects would not have observable consequences since they would be washed away during the $\sim\!\! 55$ e-folds of inflation (that stretch the Bohr radius to the edge of the solar system!). However, it was shown some 15 years ago that if these effects are to create excitations over the assumed BD vacuum at the $\t\eta=\t\eta_\star$, then these excitations would persist: Because of stimulated emission effects, their number density would remain essentially constant \cite{Agullo_2011,Ganc_2012}. Therefore, one is led to ask: Does the pre-inflationary evolution from $\t\eta=\t\eta_{{}_{\rm B}}$ create such excitations at $\t\eta=\t\eta_\star$? If they do, for which modes? If  $\ell >50$ modes were affected, they would be in conflict with observations. Conversely, if the power spectrum were to change only for modes that are super-Hubble today, then LQC would leave predictions of standard inflation unchanged for \emph{all} observable modes. 

To investigate this issue, {let us first recall from section \ref{s4.2.1} that departures from standard inflation can occur because of the evolution in the deep Planck regime near the bounce and in this regime $\U$ is negligible for kinematic energy bounces under consideration. Therefore the evolution of perturbations in this regime is governed by Eq. (\ref{v1}) with $\U\approx 0$.} Since the scalar curvature of the dressed metric $\t{g}_{ab}$ is given by $\t{R}(\t{\eta})/6 = (\t{a}^{\prime\prime}/\t{a}^3)(\t\eta)$ and the physical wave-number is given by $k_{\rm phy} = k/\t{a}(\t\eta)$, it follows from (\ref{v1}) that the curvature effect would be negligible for modes with $k_{\rm phy}^2 \gg \t{R}/6$, but significant for the $k_{\rm phy}^2 \lesssim \t{R}/6$ modes. At the bounce, $\t{R}/6$ reaches its maximum value $\t{R}_{\rm B}/6 = [(24\pi)^2/4 \mathring{\Delta}^3] \lp^{4}$. This fact introduces a new length scale, $\mathfrak{L}_{\rm LQC}$,  given by  $\t{R}_{\rm B}/6 =:(\mathfrak{L}_{\rm LQC})^{-2}\approx 10.3\, \lp^{-2}$. Since the initial quantum state of perturbations is specified taking the bounce into account (as in section \ref{s4.2}),  modes with $k_{\rm phy} (\t\eta_{{}_{\rm B}})\, \lesssim \, (\mathfrak{L}_{\rm LQC})^{-1}$\, are excited in the evolution from $\t\eta_{{}_{\rm B}}$ to $\t\eta_\star$, and hence are not in the BD vacuum at $\t\eta=\t\eta_\star$. Note the fascinating interplay between \emph{the very small and the very large}. On the one hand, the big bang singularity is resolved because of quantum geometry effects that provide a natural UV cutoff through the area gap $\mathring\Delta$. Then the fact that the curvature $\t{R}_{\rm B}$ at the big bounce is finite and universal provides a natural UV length scale $\mathfrak{L}_{\rm LQC}$. For perturbations, on the other hand, it is the modes whose physical wavelengths are \emph{large} compared to $\mathfrak{L}_{\rm LQC}$ at the bounce time $t_{\rm B}$  that experience the curvature in the Planck regime and are excited in the pre-inflationary evolution between $\t\eta_{{}_{\rm B}}$ and $\eta_\star$. As we discuss below, these turn out to be the modes with largest wavelength that we can observe today! Thus, there is an unforeseen `cosmic tango' between the very small and the very large \cite{ags}.  

Turning to observations, as noted in section \ref{s5.1}, power spectra are presented as functions of $\ell$, using a $Y_{\ell,m}(\theta,\varphi)$ decomposition in the {physical space}. Therefore one needs to compute the value of $\ell$ that corresponds to $k_{\rm phy}(\t\eta_{{}_{\rm B}}) = (\mathfrak{L}_{\rm LQC})^{-1}$. This involves two steps: First noting that the corresponding co-moving wave number $\klqc$ is given by $\klqc = (\mathfrak{L}_{\rm LQC}^{-1})\times (\tilde{a} (\t\eta_{{}_{\rm B}}) )$ (with $\tilde{a}(t_{\rm now}) =1$), and then converting $\klqc$ to $\ell$.  The second conversion is a standard exercise and does not need any external input. But the first step depends on the number of e-folds between $\t\eta_{{}_{\rm B}}$ and now. Since we know the number of e-folds from the `onset' of inflation, $\t\eta=\t\eta_\star$, to now from standard calculations, we only need to calculate the number of e-folds between  $\t\eta_{{}_{\rm B}}$ and $\t\eta_\star$. {As discussed in section \ref{s4.2.1}, in the detailed LQC investigations the background FLRW geometries are such that the number 
of pre-inflationary e-folds is $\sim\!16$ between $\t\eta_{{}_{\rm B}}$ and $\t\eta_\star$ (specifically, $15.00$ for quadratic and $16.83$ for Starobinsky  \cite{Ashtekar:2016wpi}).} Rather general arguments of \cite{Bhardwaj_2019} strongly suggest that the conclusions will be similar much more generally so long as the kinetic energy of the inflaton dominates over its potential energy at the bounce. For this wide class of situations, the pre-inflationary LQC evolution affects modes with $\ell \lesssim 30$. This implies that the LQC predictions for power spectra would be the same as those of standard inflation for $\ell \gtrsim 50$ --the range in which the statistical errors are small and there is excellent agreement between standard inflation and observations-- but leaves the door open for differences from standard inflation for the longest wavelength,\, $\ell \lesssim 30$ modes --for which the statistical error bars are significant and anomalies indicate departures from predictions of standard inflation. Consequently, the LQG community has invested considerable effort over the last decade in investigating the second regime, focusing on possible alleviation of anomalies. To illustrate the current status, we will discuss some of the highlights in the next subsection.

\subsection{LQC Results}  
\label{s5.3}

As discussed in section \ref{s4.2.2}, LQC groups have carried out detailed investigations of observable predictions using different initial conditions at the bounce. There are also some differences in the underlying theoretical frameworks. Nonetheless their predictions for observable modes in the CMB are very similar. To illustrate the current status in a concise manner, we will discuss results from two sets of investigations. Both use the 2018 PLANCK data (released in 2020) and provide complementary perspectives on anomalies.

\bfig 
\ig[width=2.8in,height=2.2in]{powerspectrum.JPG}
\hskip0.8cm 
\ig[width=3.3in,height=2.1in,]{ClTT.JPG}
\caption{\emph{Left Panel: The primordial power spectrum of LQC}: The LQC suppression factor $f(k)$ is less than $1$ for $k\lesssim 10 \klqc \simeq 3.6\times 10^{-3}{\rm Mpc}^{-1}$ for both the Starobinsky and quadratic potentials. At short wavelengths (large $k$), or small angular scales, the LQC power spectrum is indistinguishable from the \SA   i.e.\ $f(k) = 1$ for $k \gg \klqc$. \emph{Right Panel: TT power spectra.} The spectrum from 2018 \planck data (black dots with error bars),  the LQC (dashed (blue) line) and the standard ansatz  (\SA) predictions (solid (red) line). As is usual, on the x-axis we have used a logarithmic scale for $\ell \le 50$ and linear scale for $\ell >50$. Credits: \cite{ags}.}  
\label{AAFig2}
\efig

Let us begin with the primordial power spectrum for the scalar mode curvature perturbations at the end of inflation. 
For reasons summarized in sections \ref{s1}, \ref{s4} and \ref{s5.2}, the LQC spectra in all approaches are indistinguishable from the one  based on the standard ansatz of Eq. \ref{SA} for $k \gg \klqc$, but break the (near-)scale invariance on larger angular scales. Thus it has the form  

\be \label{primordial} 
\mathcal{P}_{\mathcal{R}}(k)\, =\, f(k)\, A_{s}\, \left(\f{k}{k_{\star}}\right)^{n_{s}-1}\!\!\!,
\ee
with $f(k) = 1$ for $k \gg \klqc \!\simeq\! 3.6 \times 10^{-4}\, {\rm Mpc}^{-1}$\!,\, but 
$f(k) \not= 1$ for $k \!\lesssim 10 \klqc$. By inspection, $f(k)$ is the ratio $\mathcal{P}_{\rm LQC}(k)/\mathcal{P}_{SA}(k)$. The (near-)scale invariance encoded in (\ref{SA}) is a prediction of standard inflation. Its breakdown in LQC can be traced back directly to the fact that the long wave-length $k \lesssim\! 10\, \klqc$ modes are excited during the pre-inflationary epoch and are not in the Bunch-Davies vacuum at $\t\eta=\t\eta_\star$. Therefore,  departure from (near-) scale invariance occurs also for tensor modes, and is a robust feature of LQC. 

The left panel of Fig.~\ref{AAFig2} shows the ratio $f(k)$ for the Starobinsky and quadratic potentials from the first  approach \cite{agjs,ags}. Now, modes with $k < 4.4 \times 10^{-4} {\rm Mpc}^{-1} \equiv k_{\rm min}$ are not directly observable in the sense that their physical wavelength exceeds the radius of the universe observable today. Let us first focus only on the observable modes $k > k_{\rm min}$ in the plot and return to the rest at the end. For $k > k_{\rm min}$, the power spectra for the two potentials are indistinguishable and there is a monotonic power suppression for $k \lesssim 10 \klqc$. Since LQC uses the same software to evolve the primordial spectrum and obtain theoretical predictions for the TT, TE and EE power spectra as in standard inflation, there is power suppression for $\ell \lesssim 30$, of these spectra as well. The right column of Fig.~\ref{AAFig2} and the two columns of Fig.~\ref{AAFig3} provide the details of this suppression. It is clear from these plots that LQC alleviates the power suppression anomaly discussed in section \ref{s5.1}. Can one quantify the improvement?

\bfig
\ig[width=0.465\textwidth]{ClTE.JPG}
\hskip1cm
\ig[width=0.45\textwidth]{ClEE.JPG}
 \caption{\footnotesize{\emph{TE and EE power spectra.} The 2020 \planck spectrum (black dots with error bars),  the LQC (dashed (blue) line) and the standard ansatz  (SA) predictions (solid (red) line). Credits: \cite{ags}.}} \label{AAFig3}
\efig

For standard inflation, the mismatch with observations has been quantified in detail using the TT power spectrum. It turns out that the tension between observations and predictions with standard inflation is brought out more clearly if one returns to the correlation function $C^{\TT}(\theta)$ in the physical space --generally written simply as $C(\theta)$ in the literature-- shown in the right panel of Fig.~\ref{AAFig1}. The observed $C(\theta)$ (the black, dotted curve) is very close to zero for $\theta > 60^\circ$, while the prediction of standard inflation (the red curve) departs \emph{significantly} from zero almost everywhere at these large angles. The extent of this disparity is not evident in the left panel of Fig.~\ref{AAFig1} because for any given angle $\theta_\circ$, in the spherical harmonic decomposition \emph{all} $C_\ell$ contribute to $C(\theta_\circ)$. This tension between the prediction of standard inflation and observations was evident already in the WMAP data and since then it has been argued that the number $S_{1/2} := \int_{-1}^{1/2}\left[C(\theta)\right]^2 {\rmd}(\cos\theta)$ is especially well suited to test theoretical predictions because it is a  \emph{direct} measure of the cumulative power at angles $\theta \geq 60^\circ$
\cite{SpergelEtAl2003,SarkarEtAl2011,SchwarzCopiHutererStarkman2016,AkramiEtAl2020}.
The observed value of $S_{1/2}$ is $\sim 1209$, while the theoretical prediction from \SA is $\sim\! 42496$, over \emph{$35$ times larger!} This is a succinct encoding of the power suppression anomaly. 

What is the quantitative prediction in LQC? The left panel of Fig.~\ref{AAFig4} shows the result: As in Fig.~\ref{AAFig1}, the solid black dots and the red line represent the observed values and those predicted by the standard inflationary ansatz, while the dashed line represents the LQC predictions. Visually it is clear that the LQC curve is  significantly closer to observations. Quantitatively, the value of $S_{1/2}$ is reduced to $\sim\!14308$; the difference from the observed value is reduced by a factor of 3 relative to standard inflation. This provides a precise measure of the alleviation of the power suppression anomaly.

\bfig
\ig[width=0.53\textwidth]{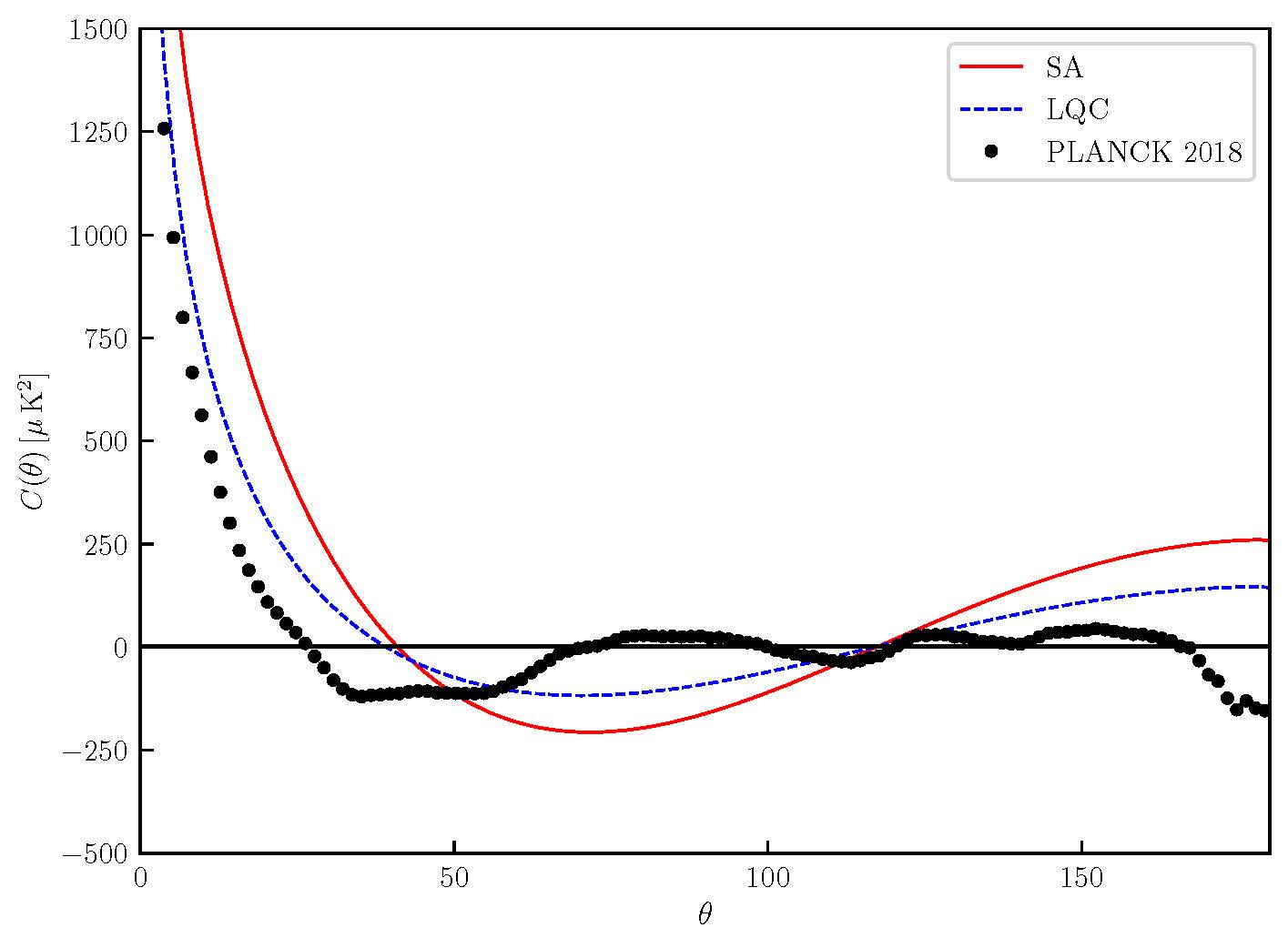}
\hskip1cm
\ig[width=0.42\textwidth]{tauAl.JPG}
\caption{\emph{Left Panel: The temperature-temperature angular power spectrum $C(\theta)$.} The 2020 \planck spectrum (thick black dots),  the LQC  (dashed (blue) line), and the standard ansatz (solid (red) line) predictions. The LQC predictions are closer to the observed PLANCK  data points. \,\, \emph{Right Panel: $1\sigma$ and $2\sigma$ probability distributions in the $\!A_{L}-\tau$ plane.} Predictions of the \SA (in red) and LQC (in blue). Vertical lines denote the mean values of $\tau$ for \SA and LQC. It is evident that $A_L\!=\!1$ is outside the $1\sigma$ contour for \SA while is restored within $1\sigma$ for the LQC model. Credits: \cite{ags}. } 
\label{AAFig4}
\efig

There is a second anomaly associated with the gravitational lensing amplitude $A_L$, set to $1$ in the original Planck analysis. Once the six cosmological parameters are determined using best fits to all four power spectra, one can introduce a new parameter $A_L$, the lensing amplitude, normalized so that $A_L\!=\!1$ in the six-parameter FLRW model, and allow it to vary. This is a conservative way of marginalizing over the systematics of the data. Therefore, departure from the value $A_L\! =\!1$ signals a tension with predictions based on the six parameter model. The PLANCK team   reported the value $A_L\! =\! 1.180\pm 0.065$ (using PLANCK TT+TE+EE+lowE, and allowing $A_L$ to vary) and $A_L \!=\! 1.243\pm 0.096$ (using PLANCK TT+lowE, and allowing $A_L$ to vary) \cite{Planck2018Parameters}. The preference for $A_L > 1$ at about $3\sigma$ level raised an alarm that there may be a `crisis for cosmology' \cite{Di_Valentino_2019}. 

This tension drew attention of the LQC community. First, they found a general relation that had not been noticed before: If there were \emph{any} mechanism leading to  power suppression below a scale, say $k_\circ$, it would also lead to an increase in the cosmological parameters $A_s$ and $\tau$, and a decrease in $A_L$ \cite{ags}. The extent of these changes depends, of course, on the specific primordial power spectrum considered. The effect of the LQC  power suppression of Fig.~\ref{AAFig2} is brought out in the $A_L\!-\!\tau$ plot shown in the right column of Fig.~\ref{AAFig4}. While the value $A_L\! =\!1$ lies outside the $1\,\sigma$ contour for the standard ansatz (\ref{SA}), it is brought to within the $1\,\sigma$ contour in LQC, alleviating the anomaly.

Subsequently, starting in 2022, several groups have reanalyzed the 2018 Planck data using the alternative likelihood pipelines. In some of them \cite{Rosenberg2022} the tension originally found by the PLANCK team is reduced, but the value $A_L\!=\!1$ continues to lie outside the $1\sigma$ contour, while in the more recent ones \cite{Tristram2024}, it is brought well within the contour. Thus the status of the $A_L$-anomaly depends on the likelihood pipelines. A  recent robustness study found a residual preference for $A_L >1$ at about $(1.3\sigma-1.8\sigma)$ level \cite{Addison2024}. The general argument summarized above suggests that for any given pipeline, the LQC primordial spectrum will bring the value of $A_L$ closer to one and reduce  the tension. On the observational side, independent measurements such as those from ACT and SPT lensing are needed to settle the issue definitively. 

\bfig
\ig[width=0.43\textwidth]{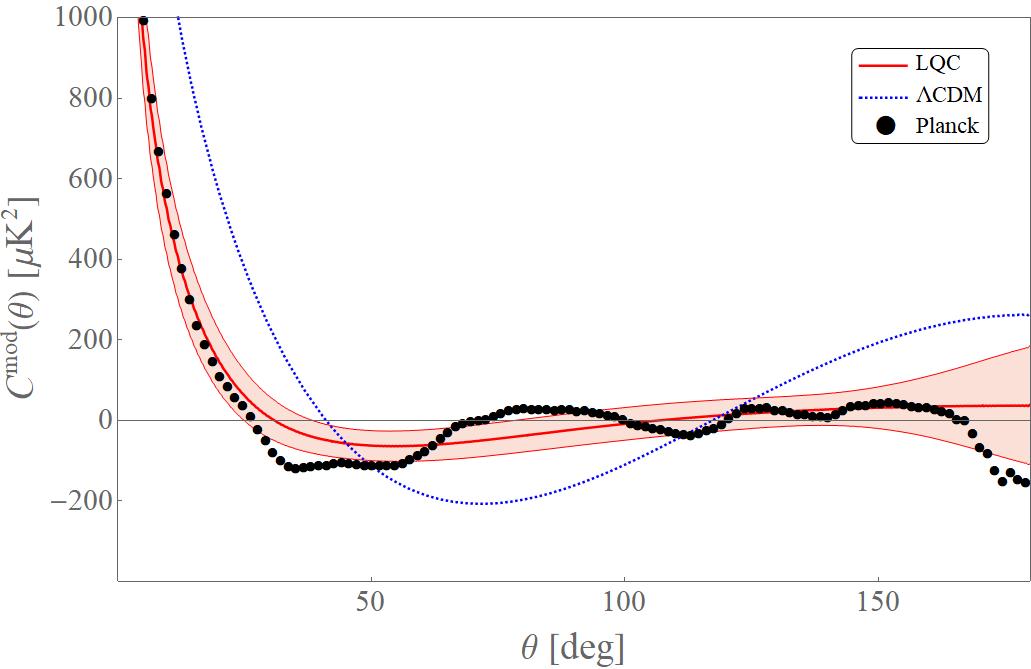}
\hskip1cm
\ig[width=0.43\textwidth]{A1mod.JPG}
\caption{\emph{Left Panel: Power suppression due to non-Gaussian modulation.} The 2020 \planck spectrum (thick black dots), and predictions based on the standard ansatz (dashed (blue) line) and LQC  (solid (red) line). Power is significantly suppressed in LQC because of the enhancement of coupling between super horizon and observable modes caused by the violation of scale invariance at large angular scales.\\
\,\, \emph{Right Panel: The dipole amplitude $A_1$:} Scale dependence of the dipolar modulation implied by the correlations generated by the LQC bounce. PLANCK observations show significant modulation only for low $\ell \in [2,64]$ with amplitude $A_1 \approx 0.07$. Credits: \cite{Agullo:2021oqk}.} 
\label{JOFig}
\efig

So far, we have focused on the directly observable modes $k > k_{\rm min}= 4.4 \times 10^{-4} {\rm Mpc}^{-1}$. However, as Fig.~\ref{AAFig2} shows, the LQC primordial spectrum of \cite{agjs,ags} starts growing for modes with $k < k_{\rm min}$. Other approaches within LQC use different initial conditions, leading to slightly different Heisenberg states, and hence somewhat different primordial power spectra in which the growth can be even more pronounced for $k \lesssim k_{\rm min}$ (and, in some cases, starts already at $k \lesssim \klqc$ \cite{aan3,Agullo:2021oqk}). While these super-horizon modes are not directly observable they can, nonetheless, have indirect effects on observable modes through mode-coupling of non-Gaussianities \cite{Agullo2015,Agullo2018}. These effects have not been investigated in the framework discussed above \cite{agjs,ags} because non-Gaussianities refer to three-point correlations while the only two-point functions have been calculated in that framework so far. We will now summarize the findings from a  second approach in which non-Gaussianties have been analyzed and, furthermore  provide a novel avenue within LQC to address anomalies associated with the dipolar modulation and preference for odd parity \cite{Agullo:2021oqk,Agullo2021GenRelGrav,Agullo2021ClassQuantGrav}.

In this analysis, there are again $\sim\!16$ e-folds between the bounce time $\eta_{{}_{\rm B}}$ and the `onset' of inflation $\eta_\star$, so the quantum state $\Psi_{\rm phy}$ is the same as in \cite{ags}. The state $\psi$ of cosmological perturbations is again adiabatic but different from the one based on `minimizing uncertainties' \cite{AshtekarGupt2017}. In particular, it is specified before $\eta=\eta_{{}_{\rm B}}$ when all the observable modes are well within the curvature radius and the primordial spectrum shows a growth already around $k_{{}_{\rm LQC}}$. One finds that there are strong three-point correlations between the super horizon modes $k<k_{\rm min}$, and the longest wave-length observable modes $k_{\rm min}\! <k\! < \klqc$. Therefore, the coupling between one super-horizon and two sub-horizon modes can modify the two-point correlation function between sub-horizon modes. The modification does not change the mean but can change the variance. As a result features in the CMB can become more likely to be observed in presence of non-Gaussianities than without them. In particular anomalous features associated with two-point correlations --such as power spectra--  can cease to be anomalous once the non-Gaussian modulation is included. 
This approach emphasizes the probabilistic nature of the origin of anomalies and analyzes the modifications of the probability distribution due to LQC effects, while in the first approach \cite{agjs,ags} we discussed above, the marginalized probability distributions, \emph{including the maximum likelihood values}, change. The two approaches are complementary, providing different perspectives on the anomaly alleviation in LQC.  

The left panel of Fig.~\ref{JOFig} is the analog of the left panel of Fig \ref{AAFig4} in this approach, showing power suppression at large angles through $C(\theta)$. The close similarity of the two plots brings out the robustness of LQC predictions. But while the first approach provided a specific value of the LQC-corrected  $S_{1/2}$ now the conclusion is that the probability of finding $S_{1/2} \lesssim 1209$ once the non-Gaussian modulation is taken into account is approximately $16\%$ which is equivalent to saying that observed suppression is around one standard deviation, a significant improvement since the probability is $<0.5\%$ with standard inflation \cite{Schwarz:2015cma}. 

Next, let us discuss the dipolar anomaly, which was not included in the analysis of the first approach \cite{agjs,ags}. Recall that it refers to the correlations between multipoles $\ell$ and $\ell+1$ of the temperature distribution (and \emph{not} to its {\smash{$\ell =1$}} dipole moment).  These correlations have been modeled by two parameters, a number $A_1$ and a direction $\h{d}$ via $T(\h{n}) = T_0(\h{n})(1+ A_1 \h{n}\cdot\h{d})$, where $\h{n}$ is the direction of observation of the temperature $T$ on the celestial sphere. It is clear that this ansatz affects all $\ell$, not just $\ell =1$. The expression in the bracket `modulates' the temperature map by adding a dipole character, thereby violating isotropy. The PLANCK observations imply a dipolar modulation at a $3\sigma$ level leading to $A_1 = 0.68\pm 0.23$ but only in the low multipole bin ($\ell \in [2, 64]$); for higher multipoles bins $A_1=0$ is compatible with observations at a $2\sigma$ level. Thus, the observed amplitude has a strong \emph{scale dependence}. Finding a mechanism to generate such a scale dependent modulation has been theoretically challenging. The specific non-Gaussianities produced by LQC has provided such a mechanism in this approach. Also, it is quite remarkable that the same mechanism leads to the monopolar power suppression \emph{and} the dipolar modulation; the two phenomena have been regarded as unrelated!

We would like to conclude with an observation. The results we summarized show that the idea of using the coupling between unobservable and observable modes to address anomalies is very attractive. But there is also an associated danger. The mechanism is based on strong three-point correlations and there are stringent  upper limits on non-Gaussianities for observable modes. At first it may seem that these observations would not restrict the three-point functions in which (at least) one of the modes is super-horizon. But an imaginative data-analysis showed that this expectation is incorrect: certain bouncing models predicting large three-point correlations can be ruled out \cite{van_Tent_2023}! {Based on an approximation introduced in \cite{Agullo2018}, it was then claimed that LQC is one of them. However, the claim is not valid because that approximation ignores the fact that there are large oscillations in these non-Gaussianities. A subsequent investigation studied this issue in detail and found that once the oscillations are taken into account properly, contributions to non-Gaussianities from the LQC bounce do meet the stringent observational bounds \cite{K:2023gsi}. This episode is interesting because it brings out two subtleties: (i) observations can severely constrain non-Gaussianities even when one of the modes involved is \emph{super-horizon} and therefore not directly observable; and (ii) non-Gaussianities with large amplitudes are not a danger in themselves if they come with large oscillations. (For further details, see \cite{BigBounceYouTube}.) Perhaps the most interesting part of the LQC analysis summarized in \cite{Agullo:2021oqk} is that it illustrates a mechanism to alleviate anomalies while meeting the stringent observational constraints on non-Gaussianities. }
\vskip0.2cm

\emph{Remarks:} \vskip0.1cm

{1. In the first approach to anomalies \cite{agjs,ags}, already the primordial spectrum is suppressed for the observable modes in the range $k_{\min} < k < \klqc$ but the power starts growing for super horizon modes $k <k_{\rm min}$. It would be interesting to compute non-Gaussianities in this approach and investigate the effect of coupling between super-horizon and observable modes on power suppression, di-polar modulation, and other anomalies as in the second approach \cite{Agullo:2021oqk,Agullo2021GenRelGrav,Agullo2021ClassQuantGrav}. Because power is already suppressed for observable modes, the modulation induced by non-Gaussianities may further improve the alleviation of all anomalies.}

2. The Planck-scale physics of cosmological perturbations has also been studied in detail in the framework of the modified LQC models introduced in subsection \ref{s2.4}. These investigations range from inflation and its viability in these models \cite{mLQCinfLSW,mLQCinfSPBCWW}, to the introduction of cosmological perturbations \cite{mLQCpertGQMMSP,mLQCpertCGGQMM,mLQCpertPSW}, the computation of their primordial power spectra \cite{mLQCPPSA,mLQCPPSLSW,mLQCPPSLOSW,mLQCPPSKMMP}, and their phenomenological implications \cite{mLQCrevLSW,mLQCphenoLMS}. Special attention has been paid to the mLQC-I model, due to its asymmetric bounce connecting our Universe with a past de Sitter branch. As in standard LQC, the details of the primordial power spectra resulting from these models depend on the choice of vacuum state for the perturbations. However, they all share a common feature: For cosmological background dynamics leading to the observationally required e-folds of inflation, the power spectra only differ from the standard ansatz of Eq. \ref{SA} for wavenumbers $k\lesssim 10 k_{\mathrm{LQC}}^{\mathrm{I,II}}$, where the scales $k_{\mathrm{LQC}}^{\mathrm{I,II}}$ descend, in a similar way as $k_{\mathrm{LQC}}$, from the Planckian value of the curvature at the bounce in these models. The main reason why this value is different than in standard LQC is that the maximum energy density at the bounce is different in mLQC-I and mLQC-II (see Eq. \ref{rhom}). This difference is, however, very small: Only a factor of $\sim\!4$ smaller (mLQC-I) or larger (mLQC-II) than in standard LQC (for the value $\mathring\Delta \approx 5.17 \lp^2$ of the area gap in LQG used in all approaches). {Furthermore, it cannot be detected in CMB even in principle because it is degenerate with the number of pre-inflationary e-folds.} Other novelties in the way in which scale-invariance is broken by LQC effects varies from one choice of vacuum to another. For instance, low-order adiabatic states and states that are of Bunch-Davies type in the past de Sitter branch of mLQC-I lead to a variable amount of power amplification for low $k$ \cite{mLQCPPSA,mLQCPPSLSW,mLQCPPSLOSW,mLQCrevLSW,mLQCphenoLMS}. However, the { Non-Oscillatory vacua obtained using Asymptotic Hamiltonian Diagonalization (discussed in section \ref{s4.2}}) lead to no appreciable difference in the shape of the power suppression between all three models for $k\lesssim 10 k_{\mathrm{LQC}}^{\mathrm{(I,II)}}$ \cite{mLQCPPSKMMP}. The common features shared by all power spectra, and the fact that only slight differences are predicted, re-enforce the robustness of the observational predictions of LQC on the CMB vis a vis quantization ambiguities descending from full LQG. 

3. In LQC, one works within the \lcdm model adopted by CMB missions. So far, all observations are consistent with this assumption. However, as is well-known, there are also some potential tensions associated with the late time universe \cite{Riess2019,Efstathiou2020Lockdown,DESI2025DR2,Capozziello2026Review,Colgain2025DESINatAstro,refId0}.  If they persist, they could force a major revision of the model. Even in that case the conceptual framework underlying LQC will remain unaffected if general relativity continues to be the correct classical theory of gravity. In particular, one would still have a resolution of the big-bang singularity, quantum FLRW geometries, effective trajectories and wave functions sharply peaked on them, the quantum theory of fields representing cosmological perturbations, the use of the dressed metrics to simplify the task of evolving quantum fields on quantum geometries, and the existence of $(\mathfrak{L}_{\rm LQC})$ that sets the scale for new effects. There may be a new model for dark energy, or, a change in dynamics of the universe brought about by the resolution of the Hubble tension. Such shifts will presumably alter our understanding only after recombination ($z \approx 1100$) or perhaps after the matter-radiation equality occurs ($z \approx 3400$). Nonetheless, they will require a reanalysis of the CMB data, both for the standard ansatz of Eq.(\ref{SA}), and in LQC. Therefore observational consequences of LQC may change as well.}

\subsection{From observations to fundamental theory}
\label{s5.4}

As we indicated in section \ref{s2}, the area gap ${\Delta}$ serves as a built-in UV regulator in LQG, and the specific value  $\mathring\Delta \approx 5.17 \lp^2$ used in LQC is determined by the statistical mechanical calculation of the black hole entropy in loop quantum gravity \cite{abk,Meissner:2004ju}. The upper bound $\rho_{\rm max} \approx 0.41 \rho_{\rm Pl}$ of matter density, the upper bound  $\t{R}_{\rm B}/6 \approx 10.3 \lp^{-2}$ of curvature, and the LQC predictions for various power spectra discussed in section \ref{s5.3} use this value. But as in the discussion of the lensing amplitude, $A_{L}$, one can now carry out an independent consistency check: Treat $\Delta$ as another \emph{free parameter} and use the PLANCK data to constrain its value.

\bfig\hskip3cm
 \ig[width=4.0in,height=2.3in]{delta.JPG}
\caption{\footnotesize{\emph{Marginalized posterior probability distribution for $\Delta$.} The value $\mathring\Delta \simeq 5.17 \lp^2$ selected by the black hole entropy considerations is denoted by the vertical line. It lies within $1\sigma$ of the marginalized mean value $ 3.86\lp^2$ that lies to the right of the peak. Thus, there is an unforeseen internal consistency. Credits \cite{ags}.}}
\label{fig:RB}
\efig

More precisely, one can let $\Delta$ vary and obtain a posterior probability distribution for its value by letting it vary along with the 6 parameters of the \lcdm model. Recall that the \lcdm universe \emph{based on {\it SA}} does not pass that test for $A_L$: One begins by assuming $A_L =1$ but when it is allowed to vary, it prefers a larger value and the discrepancy lies outside the $1\sigma$ contour of the best fit value \cite{planck6}. Thus we are led to ask if the value $\mathring\Delta \simeq 5.17 \lp^2$ obtained from black hole entropy calculations lies within the 68\% confidence contour of the value preferred by the CMB observations. The test is non-trivial: there is no a priori reason to expect that $\Delta$ would have this property because the entropy calculation knows nothing about the early universe. And if it fails to satisfy this constraint, then one would have an internal tension within LQC, requiring a re-examination, as in the case of anomalies. 

Fig.~\ref{fig:RB} shows the one-dimensional marginalized posterior distribution of $\Delta$. It is remarkable that the range of values selected by the PLANCK 2018 data is quite small:
%
\be  1.26\, \lp^2\,\, < \,\,\Delta\,\, <\,\, 6.47\lp^2 \qquad ({\rm at~68\%~confidence~level}). \ee
Clearly, the value $\mathring\Delta \simeq 5.17 \lp^2$ used in section \ref{s5.3} lies within the 68\% ($1\,\sigma$) confidence level. A value of the area gap that is greater than $2\times \mathring\Delta$ is ruled out at $95\%$ confidence level while the value that is less than $0.2 \times \mathring\Delta$ is ruled out at $68\%$ confidence level.%
\footnote{Within LQG, different approaches to the statistical mechanical counting of the micro states of the black hole horizon give slightly different values for the area gap, but they are all close to $5.17\lp^2$ and well within the $1\,\sigma$ confidence level.}
Thus, there is an unforeseen complementarity between detailed conclusions drawn from very different considerations: the LQG analysis of black hole entropy and the LQC investigation of the very early universe! This agreement not only indicates a synergy between the fundamental theoretical considerations and observational data, but also provides internal consistency between the LQC treatment of background quantum geometry and its quantum field theory of cosmological perturbations.


\section{Discussion}
\label{s6} 

In this section we will begin with a short summary and then discuss future prospects and open issues. 

Thanks to the CMB missions and discoveries in astronomy made over the last three decades our understanding of the universe has undergone a radical transformation. Because of the accelerated expansion, even an eternal observer can access only a spatially finite patch of the universe. Values of cosmological parameters measured by the PLANCK mission imply that the patch accessible today is determined by initial data for Einstein's equations inside a sphere of radius of $\sim\!\!12.6 {\rm Mpc}$ on the `CMB surface' at red-shift $z\!\approx\!1100$. The inflationary scenario allows us to go much further back in time. Therefore we can ask for the radius of the corresponding sphere in the Cauchy surface at the `onset of inflation' (i.e., time $\eta=\eta_\star$ when the pivot mode $k_\star$ exits the Hubble horizon). The question is well-posed because space-time geometry is extremely well-described by a classical metric $g_{ab}$ for all $\eta\!\ge\!\eta_\star$. The answer is rather astonishing: Cauchy data on a region contained in a ball of radius $\sim\!\!2.5\times 10^7\, \lp$ of the $\eta\!=\!\eta_\star$ surface determines the relevant fields on the entire space-time region that is accessible to us today \cite{Ashtekar:2016wpi}! (This is because there are $\sim\!\! 114$ e-folds between $\eta\!=\!\eta_\star$ and the CMB surface. For comparison, the charge-radius of a proton is $10^{20}\lp$!) Put differently, if we were to assume that the universe is homogeneous and isotropic in this ball of radius $\sim\!2.5\times 10^7\, \lp$ at the `onset' of inflation when classical GR is fully adequate, then the Cauchy evolution using  known physics, astrophysics and values of cosmological parameters enables one to predict the observable features of CMB and the large-scale structure of the universe. Causality forbids the data outside the patch from influencing our causal past. 

As we saw in sections \ref{s2} - \ref{s4}, one of the striking implications of LQC is that one can push these considerations  $\sim\!\!16$ e-folds further to the past, all the way to the bounce time $\eta_{{}_{\rm B}}$, {thanks to the fact that the evolution of cosmological perturbations on quantum geometry is equivalent to that on a quantum corrected smooth metric $\t{g}_{ab}$.} Then the radius of the patch shrinks by another factor of $\sim\!\!10^6$. Since the curvature at the bounce {is} of Planck scale, a complete description of the physics around the bounce requires full quantum gravity, e.g. LQG. However, if we restrict ourselves to observations pertaining only to CMB and the large scale structure, LQC suffices. As we saw, by incorporating the relevant quantum geometry effects, LQC does retain certain features of full LQG that then leave imprints on the CMB. Although in the full theory one encounters many other issues, fortunately they are not directly relevant for cosmological observations.%
\footnote{As pointed out in section \ref{s4.2.2} this is analogous to the familiar situation in laboratory atomic physics where one does not need full QED; the spherically symmetric reduction of QED, captured by the Dirac atom, suffices.}
Thus the LQC analysis provides an explicit example supporting a conclusion of \cite{Chowdhury2019} that trans-Planckian effects are not a ``threat to inflation" but rather ``should be viewed as a window of opportunity".

In sections \ref{s4} and \ref{s5} we summarized the main steps that are used to create a bridge between theory and observations in LQC. Several groups have investigated this bridge using somewhat different methods. The main findings are essentially the same. A priori the evolution from $\eta_{{}_{\rm B}}$ to $\eta_\star$ could have inescapably led to significant departures from predictions of standard inflation for $\ell \gtrsim 50$, where the error bars are miniscule. This would rule out pre-inflationary scenarios. Interestingly, this does not occur in LQC. Predictions for small angular scales $\ell > 30$ are indistinguishable from those of standard inflation in all these investigations. Thus, the main conclusions are robust. Furthermore, there are deviations at large angular scales that, in turn, alleviate {several  CMB anomalies. Since the anomalies are seen only at a $2\sigma\!-\!3 \sigma$ level, the statistical significance of any one anomaly is low. However, {presence of two or more anomalies implies that our universe is an increasingly exceptional realization of the posterior probability distributions provided by observed correlation functions.} As noted in section \ref{s4.2.1}, the PLANCK collaboration has emphasized that alleviation of this tension is of considerable interest especially if the mechanism is rooted in physics beyond GR \cite{2016,2020}.}

\begin{table}
\begin{center}
\footnotesize
\begin{tabular}{| c | c | c | }
\hline
{\rm Parameter}   &                         {\rm SA}               &                                               \rm{LQC}
 \\ \hline \hline
$\ln (10^{10} A_s)$   &    $3.044\pm 0.014 $         &                        $3.054\pm0.015$ \\ \hline
$n_s$               &          $0.9651 \pm 0.0041$               &                      $0.9643\pm0.0042$   \\ \hline
$\Omega_b h^2$  &     $0.02238 \pm 0.00014$       &                           $0.02239 \pm 0.00015$ \\ \hline
$\Omega_c h^{2}$    &     $0.1200\pm 0.0012$         &                         $0.1200\pm0.0012$ \\ \hline
$100\,\theta_{MC}$        &              $1.04091 \pm 0.00031$          &                       $1.04093 \pm 0.00031$ \\  \hline
$\tau$           &              $0.0542\pm 0.0074$             &                     $0.0595\pm0.0079$  \\ \hline
\end{tabular}
\caption{\emph{Comparison between the Standard Ansatz (SA)\cite{Planck2018Parameters} and LQC \cite{ags}.}  The mean values of marginalized probability distributions for the six cosmological parameters, with $1\,\sigma$ ranges. The LQC column is taken from \cite{agjs,ags}.}
\label{Tab1}
\end{center}
\end{table}

As explained in section \ref{s5.1}, the PLANCK mission has measured various correlation functions \cite{planck5}. On the theoretical side, one starts by making the standard, nearly scale-invariant  ansatz of Eq.~(\ref{SA}) for the primordial power spectrum and evolves it using known astrophysics for each choice of the six cosmological parameters --$A_S, n_S, \Omega_b h^2, \Omega_c h^2, 100\,\theta_{\rm MC}$ and $\tau$\,-- to obtain theoretical predictions for four correlation functions. By comparing these predictions with observations, one arrives at the maximum likelihood values and associated error bars \cite{Planck2018Parameters}. On the other hand, in the mainstream LQC approaches the evolution starts from the bounce and leads to a somewhat different primordial power spectrum (\ref{primordial}). The two agree for $k \gg \klqc$ but, as shown in the left panel of Fig.~\ref{AAFig2}, in LQC there is power suppression for $k \!\lesssim\! 10 \klqc$, where the co-moving wave number $\klqc \!\simeq\! 3.6 \times 10^{-4}\, {\rm Mpc}^{-1}$ is set by the universal value of the curvature at the bounce. This primordial spectrum is evolved, as in the standard inflationary literature, with the six cosmological parameters as inputs. Again, a comparison with the observed correlation functions provides the maximum likelihood values for the six parameters with associated error bars.

As table \ref{Tab1} shows, for the first 5 parameters the observational error bars are extremely small, \,$<\! 0.5\%$. For these parameters, the LQC mean values are almost identical to those of standard inflation. 
But, as mentioned in section \ref{s1}, for the sixth parameter --the optical depth\, $\tau$\,-- the LQC value is\, $9.8\%$ higher! However, since the error bars for \,$\tau$\, are very large,\,$13\%$, neither value is observationally preferred at present. The left column of the Table reports results from the commonly used 2018 \planck benchmark. Since then there have been several investigations of optical depth that combine the PLANCK data with other inputs, such as the ground based polarization data from CLASS \cite{li2025measurementlargestscalecmbemode}. A particularly informative analysis \cite{Ili2025} used the latest available Planck Public Release (PR4), made a reionization focused analysis and found that the integrated value of $\tau$ is considerably more robust across reionization models. 
They reported a posterior mean of $\tau = 0.0576\pm 0.0060$. While this mean-value is closer to the LQC prediction, statistically this is not significant because the error bars are still $\sim\! 10\%$. One has to await the next generation CMB experiments such as Class \cite{Watts2020} and LiteBird \cite{LiteBIRD2023} that will significantly improve the precision of $\tau$ measurements. On a longer term, it should be possible to pin down the value of $\tau$ to $\sim\!\!1\%$ accuracy using observations of 21 cm evolution at high redshifts \cite{Fialkov_2016}, thereby decisively favoring one prediction over the other. Finally, the power suppression in the primordial power spectrum for $k \lesssim k_\circ$ in LQC also leads to a mild power suppression in the large scale B-mode (odd-parity) polarization power spectrum \cite{agjs,ags}. It may be possible to test this prediction using data from the future B-mode missions such as LiteBIRD \cite{litebirdcollaboration2026litebirdmissionoverviewmission}, Cosmic Origins Explorer \cite{core}, ECHO \cite{cmb-bharat} and Probe Inflation and Cosmic Origins (PICO) \cite{Hanany:2019} which should observe the BB spectrum if the tensor to scale ratio satisfies $r\gtrsim 0.001$.

In our view, the main achievement of LQC is that it extends the inflationary scenario to the Planck regime using a well motivated, non-perturbative approach to quantum gravity. Unlike other approaches to quantum cosmology, LQC has been able to connect conceptually fundamental notions  --such as quantum Riemannian geometry-- to CMB observations, without violating any of the observational constraints. Furthermore, thanks to a non-trivial interplay between the ultraviolet and infrared --discussed in section \ref{s5.2}-- it also alleviates tensions associated with anomalies. Thus, LQC has brought to the forefront a specific window into the Planck scale physics that can be probed through early universe cosmology. 

However, several important issues remain. We will conclude with an illustrative sample and also provide a flavor of directions in which attempts are being made to address these issues.

First, LQC has only extended the inflationary paradigm to the Planck regime. So far, it does not provide a conceptual foundation for this paradigm. As Jim Peebles puts it \cite{Peebles2016Dicke}, inflation is not a fundamental theory like general relativity but rather a ``framework on which to hang [such] a theory". Within LQG, one can envision  arriving at the Starobinsky potential systematically through a $R^2$ correction to the action (to leading order). For, as briefly discussed in section \ref{s2}, in LQC the curvature operator is represented by a holonomy and in states that are sharply peaked on effective geometries the expectation value of the holonomy can be expanded in powers of curvature of the classical geometry on which it is peaked. A principal obstacle has been that the relevant holonomy is around a loop that encloses a Planck scale area $\Delta$, the area gap, while the  phenomenologically admissible coupling constant in front of the $R^2$ term is $\sim\!10^9\, \lp^2$ for the Starobinsky inflation. Perhaps a novel input --e.g. that brings in the area of the Hubble horizon $\sim\! 10^{12} \lp^2$ during inflation-- may pave the way to ``hang'' LQG on the inflationary framework. 

A second open-ended issue concerns {choices of Heisenberg states $\Psi_{\rm phy}$ of quantum geometry and $\psi$ of cosmological perturbations discussed in section \ref{s4}. 
 The issue of whether the observed large-scale structure of the universe emerges for generic initial conditions, or  a past hypothesis is necessary, has been debated in the literature over the years, both in the context of inflation and without any reference to it  (see, e.g., \cite{Davies1983,Vilenkin1982,Page1984,Penrose2004}). But these discussions assumed that the universe began with the big bang singularity, and were not informed by the high precision CMB observations of WMAP and PLANCK that came later. In LQC the situation is qualitatively different because it is possible to carry out systematic calculations starting from the big bounce and compare the results with high precision observations of the PLANCK mission. This improvement has led the LQC researchers to adopt the second point of view and develop procedures to select specific quantum states $\Psi_{\rm phy}$ and $\psi$. However, for reasons discussed in section \ref{s4.2.2}, at present the choices are regarded as first natural candidates.} The fact that they lead to the same observable results brings out a degree of robustness. But if, for example, a future observation brings out a tension, this would be the first place to look for a major improvement. Even if no tension develops, having a more compelling principle to make this choice would put LQC predictions on a sounder footing.  

Finally, a deeper understanding of the relation between LQC and full LQG would be an important advance. As explained in section \ref{s2}, currently one first symmetry reduces the classical theory and then, in the passage to quantum theory, uses exactly the same methods as in full LQG. Can one instead start with LQG and carry out a symmetry reduction of that theory to arrive at LQC? In the analogy to atomic physics given in section \ref{s4.2.2}, this would amount to systematically arriving at Dirac's relativistic description of the hydrogen atom by a spherically symmetric reduction of full QED, rather than carrying out the reduction classically and then quantizing the system. Recall that Dirac's theory suffices for most laboratory experiments in atomic physics. However, it misses the Lamb shift --the splitting of the energy levels in $2S_{1/2}$ and $2P_{1/2}$ states of the hydrogen atom-- whose origin lies in the radiative corrections from QED. Similarly, for cosmological observations to date, LQC seems to be sufficient. But perhaps the history of the Lamb shift  will repeat itself and a much higher precision measurement will lead to the discovery of a new effect that stems from a feature of LQG that is absent in LQC! Or, one can turn the tables around and arrive at LQC by a systematic symmetry reduction of LQG in the hope of informing observers what to look for. First attempts along these lines have been made {within LQG \cite{Alesci_2016,Alesci_2018,Olmedo-Alesci,Dapor:2017rwv} and using Group Field Theory condensates \cite{Gielen:2013kla,Oriti:2024qav}}. Hopefully,  more systematic investigations will follow.

\bigskip\bigskip
{\bf Acknowledgments:} Over the years we have profited from discussions with a large number of colleagues. We would like to thank especially Ivan Agullo, Brajesh Gupt, William Nelson, Guillermo A. Mena Marugán, Tomasz Pawlowski, Param Singh and Edward Wilson-Ewing for sharing their insights. This work was supported in part by the Eberly and Atherton Research Funds of Penn State. This work was partially supported by Project No. PID2023-149018NB-C41 (B.E.N.),  PID2022-140831NB-I00 and PID2025-168050NB-I00 (J.O.) funded by MI-CIU/AEI/10.13039/501100011033 and FEDER, UE. The final version underwent a \emph{strictly linguistic} editing by GPT-6.2Astra.

\begin{appendix}

\section{Hamiltonian (hybrid) approach to perturbations in LQC}
\label{a1}	

In this Appendix we will sketch the main steps involved in the passage from the Hamiltonian framework to the space-time description of cosmological perturbations used in section \ref{s4.2}. {We will follow the route taken in \cite{hyb-inf5,hyb-inftensor}, called the `hybrid approach' in the LQC literature --rather than \cite{akl}-- to complement the main text and to bring out the quantization ambiguities mentioned in section \ref{s3.2} that are conceptually important but do not significantly change the phenomenological consequences.}

As in section \ref{s4.1}, one begins with a perturbative expansion of the GR constraints around a spatially flat FLRW space-time with an inflaton as the matter source, and truncates them at quadratic order. In the truncated theory, 
constraints that are first order in perturbations generate gauge transformations and can be eliminated by passing to the reduced phase space, coordinatized by gauge invariant variables \cite{hyb-inf5}. Thus one is left only with the Hamiltonian constraint. For definiteness in this Appendix we will use the Mukhanov-Sasaki gauge-invariant variable $v(\v{x}, \eta)$. (The final results can also be obtained using other gauge invariant fields through canonical transformations that depend only on the homogeneous phase space variables describing the background \cite{ENMMqa}.) Then, the Hamiltonian constraint assumes the form \cite{hyb-inf5,hyb-inftensor}
\begin{eqnarray}\label{CH}
\hskip -1.5cm
\mathcal{C}_H &=&\frac{1}{2a^3}\left[C_{0}+C_{2}^{(S)}+C_{2}^{(T)}\right],\quad {\rm where} \quad 
C_{0}=\pi_\phi^2-\frac{\kappa}{6}a^2\pi_a^2+2a^6V(\phi),\,\,\nonumber\\
\hskip -1.5cm
C_{2}^{(S)} &=&\frac{a^2}{(2\pi)^3}\int\,d^3k\Big[|\pi^{(v)}_{\vk}|^2+\Big(k^2+\frac{\kappa^2}{36}\frac{\pi_a^2}{a^2}-\kappa a^2V(\phi)+\mathcal{U}(a,\phi,\pi_\phi)\Big)|v_{\vk}|^2\Big]\, ,
\end{eqnarray}
and where $C_{2}^{(T)}$ has the same form as $C_{2}^{(S)}$, but with $\mathcal{U}=0$ and the scalar field $v$ replaced by each of the two polarizations of the tensor perturbations $t=a\mathcal{T}$. ($\pi^{(v)}_{\vk}$ is the momentum canonically conjugate to $v_{\vk}$.)

In the quantum theory, the kinematical wave functions $\Psi_{\rm{tot}}(a,\phi,v_{\vec{k}},t_{\vec{k}})$ of the full system  belong to the Hilbert space $\mathcal{H}_{\rm {LQC}}\otimes \mathcal{H}_{\rm{pert}}$. As explained in section \ref{s4.2.2}, {past experience with Gowdy models and} the considerations of section \ref{s3.2} lead one to a `hybrid quantization' where $\mathcal{H}_{\rm {LQC}}$ is as in section \ref{s2.2}, while $\mathcal{H}_{\rm{pert}}$ is the tensor product of Fock spaces for each of the perturbative fields, constructed from one of the vacua discussed at the end of section \ref{s4.2.2}. In this framework, back-reaction of perturbations is assumed to be negligibly small. Therefore $\Psi_{\rm{tot}}$ factors as $\Psi_{\rm{tot}}(a,\phi,v_{\vec{k}},t_{\vec{k}})=\Psi_{{}_{\rm LQC}}(a,\phi)\,\psi_{\rm{pert}}(\phi,v_{\vec{k}},t_{\vec{k}})$, where $\Psi_{{}_{\rm LQC}}$ satisfies the background quantum constraint which provides the evolution of the state in $\phi$ which plays the role of an internal clock locally. As discussed in section \ref{s4.2.1}, the initial conditions on the background quantum geometry are chosen so that $\Psi_{{}_{\rm LQC}}$ is peaked on an effective trajectory in which kinetic energy dominates at the bounce, whence the effect of the inflaton potential on the evolution of $\psi_{\rm{pert}}$ is negligible in the Planck regime. {While more general situations have also been investigated in the literature \cite{hyb-inf5,mmc-potential}, a kinetic energy dominated bounce is necessary if the LQC predictions are to be both compatible with observational constraints on inflation, and leave observable imprints on CMB \cite{AMinflation}. }

To extract physical states of the total system, one imposes the operator constraint $\h{C}_H (\Psi_{\rm tot}) =0$. 
Under the two assumptions, (i) back-reaction is negligible and (ii) the kinetic energy dominates at the bounce, the constraint becomes
\begin{equation} \hskip-2cm
i\hbar(\sqrt{\Theta}\Psi_{{}_{\rm LQC}})(\partial_{\phi}\psi_{\rm pert})\,+\, (\Psi_{{}_{\rm LQC}}) (-\hbar^2\partial_{\phi}^2\psi_{\rm pert})\,+\,\frac{1}{2}\left[\hat{C}_2^{(S)}+\hat{C}_2^{(T)}\right](\Psi_{{}_{\rm LQC}}\,\psi_{\rm pert})=0\,\,\,
\end{equation}
in the vicinity of the bounce --the only regime in which we need to use quantum geometry rather than an effective metric.
Here $\Theta$ is the geometrical part of the LQC constraint introduced in Section \ref{s2}, and $\U$ is set to zero in $\hat{C}_2^{(S)}$. By taking the inner product with the quantum state $\Psi_{{}_{\rm LQC}}$ of the background geometry one obtains the required evolution equation for $\psi_{\rm pert}$:
\begin{equation}\label{effC}
i\hbar\langle\sqrt{\Theta}\rangle(\partial_{\phi}\psi_{\rm pert})\,-\,\hbar^2\partial_{\phi}^2\psi+\frac{1}{2}\left\langle\hat{C}_2^{(S)}+\hat{C}_2^{(T)}\right\rangle \psi_{\rm pert}\, =\,0\,,
\end{equation}
where all expectation values are taken on $\Psi_{{}_{\rm LQC}}$ with respect to the inner product on the background Hilbert space $\H_{\rm LQC}$. Finally, if one restricts oneself to $\psi_{\rm pert}$ for which the middle term --with second $\phi$-derivatives-- is negligible compared to the first and the last, then (\ref{effC}) assumes the form of a Schr\"odinger equation
\be \label {sch-form}
 i \hbar\, \partial_\phi \psi_{\rm pert} \,+\,  \big({2\langle\sqrt{\Theta}\rangle}\big)^{-1}\,\left\langle\hat{C}_2^{(S)}+\hat{C}_2^{(T)}\right\rangle\,\psi_{\rm pert}=0\, \ee
{As with the assumption on the negligibility of the back-reaction, one has to check that the chosen state $\psi_{\rm pert}$ satisfies this additional assumption for all $\phi$ at the end of the calculation \cite{hyb-inf5}.} 

One can now pass from this Schr\"odinger evolution to the Heisenberg picture that is most widely used in the literature on cosmological perturbations. One expresses this evolution using the conformal time $\t\eta$, given by $\rmd\t\eta= (\langle a^2\rangle/\langle\sqrt{\Theta}\rangle)\,\rmd\phi$. Then the dynamics of 
the Fourier components $\hat{v}_{\vec{k}}$ of the Mukhanov-Sasaki scalar modes, and $\hat{t}_{\vec{k}}$ of tensor modes, has a simple form: 
\begin{equation} \label{eom}
\hat{v}_{\vec{k}}^{\prime\prime}\,+\,(k^2+ m^2(\t\eta))\,\hat{v}_{{k}}=0\,,\qquad {\rm and}\qquad	\hat{t}_{k}^{\prime\prime}\,+\,(k^2+ m^2(\t\eta))\,\hat{t}_{\vec{k}}=0\,,
\end{equation}
where $m^2$ is the expectation value in the state $\Psi_{{}_{\rm LQC}}$ of the quantum operator corresponding to the phase space function $(\kappa^2/36{a}^2) {\pi_a^2}\,-\,\kappa {a}^2V(\phi)\,+\,\mathcal{U}({a},\phi,{\pi}_\phi)$ representing the ``time-dependent mass term" in the Hamiltonian constraint (\ref{CH}), with $V(\phi)$ the inflaton potential and $\mathcal{U}(a,\phi,\pi_\phi)$ given by (\ref{eq:potU}). As usual, {tensor modes have vanishing $\mathcal{U}$.} {However, since $V$ is negligible in the Planck regime, both $V$ and $\U$ can be ignored for scalar and tensor modes there.} The discussion of this Appendix is restricted to this regime and does not hold for the later evolution in which the potential terms are not negligible. However, the argument can be generalized to include an inflationary potential exactly, provided it is small \cite{hyb-inf5}.

In the physical space, the field operators satisfy  the  wave equation (\ref{wave-v}) in Minkowski space. {Consequently, the scalar and  tensor field operators $\h\Q(\vx,\t\eta), \h\mathcal{T}(\vx,\t\eta)$ obtained by rescaling $\h{v}(\vx,\t\eta),\h{t}(\vx,\t\eta)$ by $\t{a}^{-1}$ satisfy
\begin{equation}
\widetilde{\Box}\hat\mathcal{Q}-\tilde{a}^{-2}\left(m^2+\frac{\tilde{a}''}{\tilde{a}}\right)\hat\mathcal{Q}=0\,,\qquad \widetilde{\Box}\hat\mathcal{T}-\tilde{a}^{-2}\left(m^2+\frac{\tilde{a}''}{\tilde{a}}\right)\hat\mathcal{T}=0\,,
\end{equation}
where $\widetilde{\Box}$ refers to the dressed metric defined by $\tilde{a}$. The quantization ambiguities we referred to in section \ref{s3.2} arise from different choices of factor ordering of operators entering the dressed scale factor $\tilde{a}$ in (\ref{atilde}), the conformal time $\tilde{\eta}$ and the `mass' term $m^2(\tilde\eta)$. As we explain below, the most relevant of these ambiguities concern this last term.} 
 	
Classically, the phase space function $ (\kappa^2/36{a}^2) {\pi_a^2}-\,\kappa {a}^2V(\phi)$ can be expressed as $ -\frac{1}{4}\{a\{a,a^{-3}C_0\},a^{-3}C_0\}-\frac{\kappa}{4a^4}C_0$ using Poisson brackets. (On classical dynamical trajectories, it equals $-a''/a$.) Quantization ambiguities refer to the evolution in the Planck regime close to the bounce. They arise because one can either choose the obvious self-adjoint LQC operator corresponding to the first expression, or replace the Poisson brackets with commutators in the second. The two routes yield different operators and their expectation values in the quantum state $\Psi_{\rm LQC}$ of the background are also different. {For instance, when these states are highly peaked on effective trajectories the} two methods yield, respectively,
{\be 
\frac{\kappa^2}{36}\frac{\tilde{\pi}_a^2}{\tilde a^2}-\,\kappa \t{a}^2V(\phi)\,,\qquad \mathrm{and}\qquad   
-\frac{\tilde{a}''}{\tilde{a}}\, , \ee}
which differ from one another but only in the Planck regime near the bounce under consideration. The first route has been adopted in \cite{hyb-inf5,hyb-inftensor} {(and investigations within the `hybrid approach' thereafter)} while the discussion in sections \ref{s3.2} and \ref{s5} is based on the second one. 

From a practical perspective, the main difference between the two quantization methods is the sign of {the `mass' term $m^2(\tilde{\eta})$} around the bounce: It is positive if one follows the first route and negative if one follows the second. However, its absolute value at the bounce differs only by a factor of three \cite{ENMdBMMmass}. Consequently, one would expect that the observational consequences of this quantization ambiguity to be indistinguishable from each other. This has been explicitly checked with the Asymptotic Hamiltonian Diagonalization (AHD) vacuum state (discussed in section \ref{s4.2}) for the perturbations  
\cite{MMVBYCscalar,MMVBYCtensor}.

\section{Perturbations in Bianchi I spacetimes}
\label{a2}

This appendix summarizes the gauge-invariant framework of cosmological perturbations on anisotropic Bianchi I backgrounds, following \cite{Pereira:2007yy,Pitrou:2008gk,Agullo:2020uii}, and its main physical consequences. 
This extension is both conceptually interesting and technically non-trivial because 
the evolution of gauge invariant variables leads to a coupling between scalar and tensor modes. {From an observational perspective, these anisotropic effects have striking implications. On the one hand, they allow one to place a lower bound on the number of e-folds of inflation required to avoid large anisotropic imprints in the CMB. On the other hand, the coupling between scalar and tensor perturbations can generate non-vanishing temperature–polarization cross-correlations (TB and EB), which vanish in the standard isotropic scenario.}

{\bf Background phase space and anisotropy kinematics:} We assume that the spatial slices are three dimensional manifolds $\Sigma$ with $\mathbb{R}^3$ topology. 
In a diagonal Bianchi I spacetime, the physical metric is parameterized by three directional scale factors $a_i(t)$ ($i=1,2,3$):
$$ds^2 = -N^2(t) dt^2 + a_1^2(t) (dx_1)^2 + a_2^2(t) (dx_2)^2 + a_3^2(t) (dx_3)^2.$$
Now, one has three Hubble parameters  $H_i = \dot{a}_i / a_i$. The combinations $a = (a_1 a_2 a_3)^{1/3}$ and $H = \frac{1}{3}\sum_{i=1}^3 H_i = \dot{a}/a$ represent the average scale factor and the average Hubble rate, respectively.
Because of anisotropy, we now have a non-zero shear, 
$$\sigma_{ij} = {\rm diag}\left( a_1^2(H_1 - H),\, a_2^2(H_2 - H),\, a_3^2(H_3 - H) \right),$$
and its norm provides the shear scalar $\sigma^2 = \sigma^{ij} \sigma_{ij} = \sum_{i=1}^3 (H_i - H)^2$. The matter content is again a homogeneous scalar field $\phi(t)$ with a potential $V(\phi)$. In the ADM phase space, the background metric components are $h_{ij} = {\rm diag}(a_1^2, a_2^2, a_3^2)$ and the canonically conjugate momenta to each $a_i$ is given by $\pi_{a_i}=a^3\left(\sigma_i-2 H\right)/\kappa a_i$. In LQC, the basic variables are fluxes of $E^a_i$ across surfaces, encoded in three constants $p_i$ that are also proportional to the product of two directional scale factors: $p_1\propto a_2 a_3$ and similarly for $p_2$ and $p_3$. The connection is encoded in three constants $c_i$. Therefore, phase space of  Bianchi I geometries is eight dimensional, with $(c_i\, p_i)$ encoding geometry and $(\phi, p_{\phi})$ the scalar field. The non-vanishing Poisson brackets are
\be
\{c_i,p_j\}=\kappa \gamma\, \delta_{ij}, \qquad {\rm and}\qquad \left\{\phi, p_{\phi}\right\}=1\, ,
\ee
where $\gamma$ is the dimensionless Barbero-Immirzi parameter of LQG related to the area gap via \,$\gamma\, =\,\mathring\Delta/(4\sqrt{3}\pi\gamma\lp^2)$. The quantum theory of the geometrical sector was studied in detail in \cite{awe-b1,hybrid1}, and numerical analysis \cite{djms-b1} support that the quantum dynamics of highly peaked states can be described by the effective Hamiltonian constraint, 
\begin{eqnarray}
 \mathcal{H}^{\rm eff}_{\rm BI} &=& N \bigg[ {\f{-1}{\kappa\,\gamma^2\,v}}\biggl( 
 \f{\sin(\bar\mu_1\,c_1)}{\bar\mu_1}\f{\sin(\bar\mu_2\,c_2)}{\bar\mu_2}p_1p_2\, +\f{\sin(\bar\mu_1\,c_3)}{\bar\mu_1} \f{\sin(\bar\mu_3\,c_3)}{\bar\mu_3}p_1p_3\nonumber\\
 &&+\f{\sin(\bar\mu_2\,c_2)}{\bar\mu_2} \f{\sin(\bar\mu_3\,c_3)}{\bar\mu_3}p_2p_3\biggr)+ \f{p_{\phi}^2}{2 v}\, + v\, V(\phi)\bigg].
\end{eqnarray}
 where $v=\sqrt{p_1p_2p_3}$, $\bar\mu_1\equiv \sqrt{\mathring\Delta} \,\sqrt{\f{p_1}{p_2\,p_3}}$, and similarly for $\bar \mu_2$ and $\bar\mu_3$.  Effective solutions can be obtained by solving the equations of motion:
\begin{equation} \hskip-1cm
  \dot{c}_{i} =\left\{c_{i}, \mathcal{H}^{\rm eff}_{\rm BI}\right\} , \quad \dot{p}_{i}=\left\{p_{i}, \mathcal{H}^{\rm eff}_{\rm BI}\right\}  ,\quad \dot{\phi} =\left\{\phi, \mathcal{H}^{\rm eff}_{\rm BI}\right\} , \quad \dot p_{\phi}=\left\{p_{\phi}, \mathcal{H}^{\rm eff}_{\rm BI}\right\}, 
\end{equation}
using as initial data $\phi(t_0)$, $c_i(t_0)$ for $i=1,2,3$ (and the sign of  $\pp(t_0)$) at some time $t_0$. 
There is some degeneracy because distinct choices of $p_i(t_0)$ lead to physically equivalent solutions. 

There are interesting similarities and differences vis a vis FLRW dynamics, studied in detail in \cite{Gupt:2013swa}, which can be summarized as follows. First, while the energy density of the scalar field $\phi$ is bounded above by $\rho_{\rm max}= 0{.}41$ in Planck units, this upper bound can only be reached in the absence of anisotropies, i.e.\ when $\sigma^2=0$. Second, the shear squared $\sigma^2$ is also bounded above by $\sigma^2_{\rm max}= 11.57$ in Planck units. Third, as long as the matter sector satisfies the null energy conditions, all strong curvature singularities are resolved as in the FLRW case. The classical singularity is replaced by a cosmic bounce where the mean scale factor $a$ is non-zero while the mean  Hubble rate $H$ vanishes. However, interestingly, neither the energy density nor the shear squared attain their maximum values exactly at the time of the bounce in generic situations. The fourth interesting feature is that  while $\sigma^2$ has time dependence $\sim\!a^{-6}(t)$ in the classical regime, neither $\sigma^2 a^{6}$ nor  $\sigma_i a^{3}$ are constants of motion in the quantum corrected effective theory. However, the combinations 
\begin{equation}\label{eq:Oi}
  O_1 = c_1p_1-c_2p_2,\quad O_2 = c_2p_2-c_3p_3,\quad  O_3 = c_3p_3-c_1p_1,
\end{equation}
are exact constants of motion (in both the classical and the effective theory).

Finally, let us note that in classical and effective LQC, inflation persists even if anisotropies are large at early times before the onset of inflation \cite{Gupt:2013swa,Pereira:2015pga}, providing a robust mechanism for the universe to quickly isotropize. 

{\bf Perturbations as gauge-invariant variables:} Because the spatial rotational symmetry $SO(3)$ is broken down to discrete reflection symmetries by the background shear, scalar, vector, and tensor modes do not strictly decouple as they do in FLRW cosmologies. However, unlike in the classical theory, in the effective Bianchi I LQC dynamics there are asymptotic regimes (away from the bounce) where this rotational symmetry is restored! This justifies a decomposition for perturbations. 

To isolate gauge-invariant observables, one carries out an order-by-order expansion as the one discussed in section \ref{s4.1}. After a suitable canonical transformation, one is again able to identify gauge invariant variables. As in the FLRW case, $S(\vec{k})=\sqrt{4\kappa}\,  \mathcal Q(\vec{k})$ is the scalar perturbation and the tensor modes $T_1$ and $T_2$ represent  the $+,\,\times$ polarizations. In the presence of anisotropies, these fields are {\em coupled} to each other, unlike in FLRW. This is manifest by looking at their equations of motion
\be \label{eqginper}\ddot {\cal S}_{\mu}(\vec k)+3\, H\, \dot {\cal S}_{\mu}(\vec k)+\frac{k^2}{a^2}\,  {\cal S}_{\mu}(\vec k)+\frac{1}{a^2}\, \sum_{\mu'=0}^2\, {\cal U}_{\mu\mu'}\, {\cal S}_{\mu'}(\vec k)=0\, , \ee
where ${\cal S}_\mu(\vec k) =(S(\vec k),T_1(\vec k),T_2(\vec k))$ is the collection of gauge invariant perturbations, dots indicate derivatives with respect to cosmic time, and $k^2(t)\equiv a^2(t)\, \left(\frac{k_1^2}{a_1^2(t)}+\frac{k_2^2}{a_2^2(t)}+\frac{k_3^2}{a_3^2(t)}\right)$. The potentials $ {\cal U}_{\mu \mu'}$ do not vanish for $\mu\neq \mu'$ if the shear does not vanish. Therefore, there is a dynamical coupling of the fields $S(\vec k)$, $T_1(\vec k)$ and $T_2(\vec k)$. The explicit form of the potentials can be found in \cite{Pereira:2007yy} for the classical theory and in \cite{Agullo:2020uii} for effective LQC. In the isotropic limit, the off-diagonal components of $ {\cal U}_{\mu \mu'}$  vanish and one recovers the familiar evolution of uncoupled scalar and tensor modes in FLRW. Finally, for tensor perturbations, it is convenient to replace the fields $T_{1}(\vec k)$ and $T_{2}(\vec k)$
by the complex combinations 
\be
{\cal S}_{\pm 2}(\v k)=\frac{1}{\sqrt{2}}\left(T_1(\v k) \mp i\, T_2(\v k)\right)\, \ee
representing right- and left-circularly polarized tensor modes (with helicity $\pm 2$). 

In order to extract the CMB predictions, one needs to quantize the coupled system. Following the procedure summarized in section \ref{s4.2}, one expands the field operators using creation and annihilation operators: 
\be \label{fopk} \hat {\cal S}_{s} (\vec k,t)=\sum_{\lambda} \,\left[\boldsymbol v^{(\lambda)}_{s}(\vec k,t)\, \hat a_{\lambda}(\vec k)\, +\bar {\boldsymbol v}^{(\lambda)}_{s}(-\vec k,t)\, \hat a^{\dagger}_{\lambda}(-\vec k)\right]\,, \ee
where $s=0,\pm 2$ corresponds to the helicity of each perturbation, $\boldsymbol v^{(\lambda)}_{s}(\vec k,t)$ is a basis of three orthonormal solutions to the above coupled system of equations, each one labeled by the index $\lambda=1,2,3$, and $\hat a_{\lambda}(\vec k)$ and $\hat a^{\dagger}_{\lambda}(\vec k)$ are the creation and annihilation operators satisfying 
\be [\hat a_{\lambda}(\vec k),\hat a_{\lambda'}(\vec k')]\,=\,0 \, , \ \ \  [\hat a_{\lambda}(\vec k),\hat a_{\lambda'}^{\dagger}(\vec k')]\,=\,\hbar (2\pi)^3 \delta_{\lambda\lambda'}\,\delta_{\vec k, \vec{k}'}\, . \ee
The state annihilated by $\hat a_{\lambda}(\vec k)$ for $\lambda=1,2,3$ and all $\vec k$ is the Fock vacuum. 

The primordial power spectra $\mathcal{P}_{ss'}(\vec k)$ are defined from the two-point correlation functions of the fields $\hat {\cal S}_{s} (\vec k)$ in Fourier space, and they take the form
\be \label{FPS} \mathcal{P}_{ss'}(\vec k,t)=\hbar\, \frac{k^3}{2\pi^2} \, \sum_{\lambda}\, \left[{\boldsymbol v}^{(\lambda)}_s(\vec k,t)\,\bar {\boldsymbol v}^{(\lambda)}_{s'}(\vec k,t)\right]\, .\ee
These power spectra satisfy a number of properties related to reality conditions and parity invariance of the vacuum state \cite{Agullo:2020wur,Agullo:2020iqv}. Consequently, one obtains an expansion in terms of spin-weighted spherical harmonics $ _{s-s'}Y_{LM}(\hat k)$, given by
\be \label{PssLM} {\cal P}_{ss'}(\vec k)=\sum_{L=|s-s'|}^{\infty}\sum_{M=-L}^L \,   {\cal P}^{LM}_{ss'}(k)\ _{s-s'}Y_{LM}(\hat k) \, . \ee
In this expansion  ${\cal P}^{LM}_{ss'}(k)$ are spin-weighted scalars under rotations. In the isotropic limit, only the power spectra with $s=s'$ are nonvanishing.

These power spectra keep all the information about the history of the universe. Even though  anisotropies in the metric dilute very quickly during inflation, the anisotropic features imprinted in the power spectra are only redshifted outside the horizon. If there is a sufficient number (say $\sim\!55$) e-folds of inflation, then after reheating, these modes can reenter the horizon today and leave imprints on the angular correlation functions  of the CMB. Since the observed spacetime anisotropies are negligible, transfer functions in FLRW provide very good approximations of the actual transfer functions in these nearly isotropic Bianchi I spacetimes. Combining the latter with the power spectra, one can compute the angular correlation functions of the temperature $T$ and polarization $(E,B)$ fields. 

Let us now turn to the LQC predictions. The effective equations of motion are well defined before the onset of inflation, all the way through the bounce to well inside the collapsing branch. There, anisotropies are expected to be small enough for isotropy to be a very good symmetry of spacetime. The strategy followed in Refs. \cite{Agullo:2020wur,Agullo:2020iqv} was to use the Minkowski vacuum state in the distant past (which is  adiabatic to zeroth order),  and to evolve field operators on the background space-time, given by effective equations, through the bounce until all relevant modes exit the Hubble horizon during inflation and remain there for several e-folds of expansion. Once the correlation functions ${\cal P}_{ss'}(\vec k)$ are evaluated at late times in all possible directions of $\vec k$ and for all $|\vec k|$ that cover the observational window, one expands each ${\cal P}_{ss'}(\vec k)$ in spin-weighted spherical harmonics and uses their multipoles ${\cal P}^{LM}_{ss'}(k)$ to compute the predicted angular correlation functions $C^{XX'}_{\ell\ell'mm'}$ with $(X,X')=(T,E,B)$. One of the most interesting imprints is the nonvanishing of the off-diagonal elements $\ell\neq \ell'$ of all angular correlation functions. These allow us to set constraints on the minimum value of e-folds of inflation necessary to avoid strong anistropic features in the CMB (mainly constraining the quadrupolar multipole ${\cal P}^{2M}_{0}(k)$). However, these constraints are not strong enough to fully discard nontrivial $TB$ and $EB$ angular correlation functions, which are zero in FLRW spacetimes. But, since their magnitude is determined by the amplitude of the primordial spectra of tensor modes, it is unlikely that those correlation functions will be observed if the data prefers a very small tensor-to-scalar ratio. For details, see Refs. \cite{Agullo:2020uii,Agullo:2020wur,Agullo:2020iqv}. 

Finally, this framework has also been considered for the study of the robustness of matter bounce scenarios against anisotropies \cite{Agullo:2022klq}. In this case, the scale invariant power spectra are generated during the collapsing universe. Even if one allows only tiny anisotropies initially, they grow as $a^{-6}$ as\, $a$\, decreases.  
Therefore, perturbations can acquire large anisotropic features during evolution towards the bounce 
that are then imprinted in the late time correlation functions. 
The leading order effect is to induce anisotropies in the cosmic microwave background with a very concrete form: a scale-invariant quadrupolar angular distribution. In inflationary scenarios, anisotropies can become very large (of Planck scale) but predictions are compatible with observations, provided one has a sufficiently large number of e-folds. However, for matter dominated bounces, observations provide a strong bound on possible anisotropies in the contracting branch, which can be met, but only with fine tuning.

\end{appendix}

\phantomsection
\section*{Bibliography}
\addcontentsline{toc}{section}{References}
\bibliography{LQC-ROPP}
\bibliographystyle{jhep}

\end{document}